\documentclass[prx,aps,10pt,twocolumn,superscriptaddress,longbibliography]{revtex4-2}
\usepackage{amsmath}
\usepackage{amssymb}
\usepackage{bm}
\usepackage{booktabs}
\usepackage{array}
\usepackage{longtable}
\usepackage{graphicx}
\usepackage{adjustbox}
\usepackage{capt-of}
\usepackage{tikz}
\usepackage{hyperref}
\usepackage{physics}

\hypersetup{
  pdftitle={GMTQC: A unified theory of magnetic band topology in Spin Space Groups},
  pdfauthor={Sheng Zhang},
  colorlinks=true,
  linkcolor=blue,
  citecolor=blue,
  urlcolor=blue
}
\usetikzlibrary{arrows.meta,positioning}

\makeatletter
\@ifundefined{citenamefont}{}{}
\@ifundefined{bibnamefont}{}{}
\@ifundefined{bibfnamefont}{}{}
\@ifundefined{bibinfo}{}{}
\@ifundefined{urlprefix}{}{}
\makeatother

\def\eg{{\it e.g.}\ }

\newcommand{\SSG}{\mathrm{SSG}}
\newcommand{\ZSSG}{X^{\SSG}}

\newcommand{\Z}{\mathbb Z}

\newcommand{\LG}[1]{\mathrm{LG}(#1)}

\newcommand{\tablefont}{\scriptsize\renewcommand{\arraystretch}{1.08}}

\begin{document}

\title{GMTQC: A unified theory of magnetic band topology in Spin Space Groups}

\author{Sheng Zhang}
\affiliation{Beijing National Laboratory for Condensed Matter Physics and Institute of Physics, Chinese Academy of Sciences, Beijing 100190, China}
\affiliation{School of Physical Sciences, University of Chinese Academy of Sciences, Beijing 100049, China}

\author{Hongming Weng}
\affiliation{Beijing National Laboratory for Condensed Matter Physics and Institute of Physics, Chinese Academy of Sciences, Beijing 100190, China}
\affiliation{Condensed Matter Physics Data Center, Chinese Academy of Sciences, Beijing 100190, China}

\author{Zhong Fang}
\affiliation{Beijing National Laboratory for Condensed Matter Physics and Institute of Physics, Chinese Academy of Sciences, Beijing 100190, China}

\author{Zhijun Wang}
\email{wzj@iphy.ac.cn}
\affiliation{Beijing National Laboratory for Condensed Matter Physics and Institute of Physics, Chinese Academy of Sciences, Beijing 100190, China}
\affiliation{Condensed Matter Physics Data Center, Chinese Academy of Sciences, Beijing 100190, China}
\date{\today}

\begin{abstract}
Spin space groups (SSGs) provide a generalized symmetry framework for magnetic systems beyond conventional magnetic space groups. However, a complete band representation theory for SSGs—and, consequently, a systematic framework for characterizing symmetry and topology in SSG-symmetric magnetically ordered crystals—has remained lacking. Here, we establish a complete band representation theory and symmetry-based indicators (SIs) for all 183,498 SSGs.
We obtained the $k$-little-group irreducible corepresentations, compatibility relations, and 1,751,284 elementary band corepresentations for all SSGs, which are referred to as a generalized magnetic topological quantum chemistry (GMTQC). %We identify high-fold excitations with maximum degeneracies of 12, 16, and 16 in collinear, coplanar, and noncoplanar SSGs, respectively.
We make these results freely available through online tools on the Beijing Huairou Symmetry Platform. By using GMTQC, we present a systematic approach to exposing all SIs of band topology in magnetic systems, and identify 63,998 SSGs with nontrivial SIs. We identify the highest-fold band degeneracies, including sixteenfold spin-$3/2$ Dirac-like excitations, as well as SSG-indicated stable topology that is invisible to MSG-based SIs.
By applying this framework to magnetic structures selected from MAGNDATA, we identify many novel materials classified as filling-enforced metals, enforced semimetals, enforced semimetals with Fermi degeneracy, or SI-indicated topological magnets.
Our framework enables the systematic classification of band structures in magnetic crystals, identifies symmetry-enforced and topological phases, and establishes SSGs as a comprehensive foundation for understanding the electronic and magnonic properties of magnetically ordered materials.
\end{abstract}
\maketitle

\section{Introduction}

Symmetry plays a central role in condensed-matter physics and in the classification of topological states of matter~\cite{Qi2011RMP,Chiu2016RMP,Brad2016S,Kita2009AIPCP,Ryu2010NJP,Fu2007PRL,Brad1972CP}. Topological quantum chemistry, symmetry-based indicators (SIs), and  their extensions to magnetic crystals have made it possible to diagnose band topology systematically from symmetry data~\cite{Brad2017N,Po2017NC,Krut2017PRX,Elco2021NC,Wata2018SA,Gao2022PRB}. These advances enabled high-throughput searches and led to databases of topological materials~\cite{Tang2019N,Zhan2019N,Verg2019N,Xu2020N}. Establishing the correspondence between symmetry indicators and topological invariants has further refined the classification of crystalline topological phases and clarified the origin of anomalous surface states~\cite{Ono2018PRB,Peng2022PRB,Song2018PRX,Khal2018PRX,Song2018NC,Corn2021PRR}.
Spin space groups (SSGs) have emerged as a framework for describing non-relativistic electronic bands and magnon spectra~\cite{Brin1966PRSA,Litv1974P,Liu2022PRX,Cort2022PRB,Chen2025N}. This framework has renewed interest in unconventional magnetism~\cite{Liu2025NP,Jung2025N}, including altermagnets~\cite{Smej2022PRX}, $p$-wave magnets~\cite{Hell2023arXiv,Chen2026N} and coplanar even-wave magnets~\cite{Song2026PRX}. The range of band structures permitted by these magnetic orders calls for a unified theory of magnetic band topology in SSGs.

Recent work has systematically enumerated SSGs~\cite{Xiao2024PRX,Chen2024PRX,Jian2024PRX} and developed the representation theory and character tables of spin point groups~\cite{Litvin1977,Schi2025SP} and spin space groups~\cite{Song2025PRB,hspsite}. For calculated electronic bands in magnetic materials, IRSSG can identify the little-group irreducible corepresentations (coirreps) at any given momentum $k$~\cite{Zhang2026IRSSG}. More recently, oriented SSGs have clarified the relation between SSGs and magnetic space groups (MSGs)~\cite{Liu2026N}. In addition, the magnetic structures have been predicted based on the SSGs~\cite{Song2026arXiv,Zhou2026arXiv,Li2026PRX,Nomo2026PRX}.
These advances have revealed band phenomena beyond the scope of MSG theory, and a general classification of SSG band topology remains open. 

%Three ingredients are needed across the full enumeration. Compatibility relations (CRs) constrain how symmetry representations connect across the Brillouin zone. Elementary band corepresentations (EBRs) describe bands induced from localized states. Symmetry-based indicators detect obstructions to an atomic description from band symmetry data. Establishing these ingredients on a common footing is challenging given the scale of the problem. 

%The enumeration considered here encompasses 183,498 SSGs describing collinear, coplanar and noncoplanar magnetic orders, compared with 1,421 MSGs of types I, III and IV.

\begin{figure*}[t]
\centering
\includegraphics[width=\textwidth]{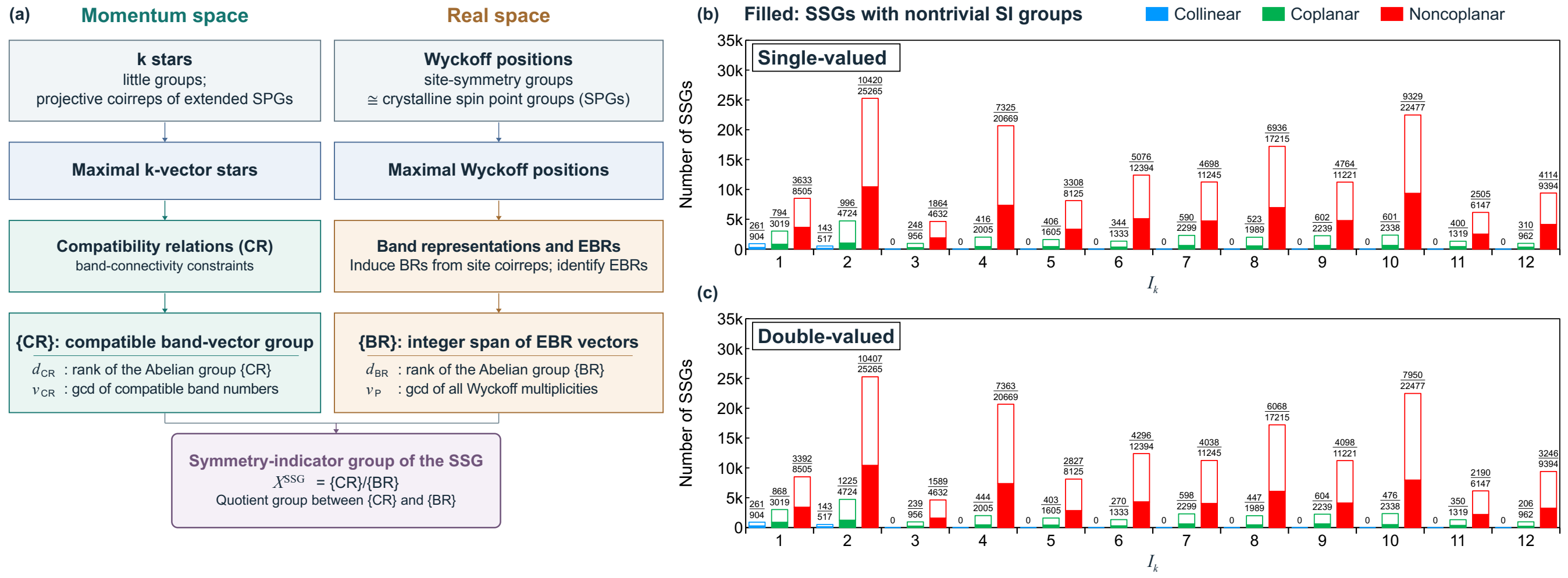}
\caption{\textbf{Framework of generalized magnetic topological quantum chemistry and results of symmetry-based indicators for all 183,498 SSGs.}
Note that the total number is counted under the restriction
$I_k\leq12$, where $I_k$ is the index of the SSG translation lattice in the parent-space-group translation lattice~\cite{Jian2024PRX}.
(a) Based on the compatibility relations and band corepresentations
of the GMTQC framework, the symmetry-based indicators are obtained
from the quotient group:
$X^{\mathrm{SSG}}=\{\mathrm{CR}\}/\{\mathrm{BR}\}$.
Here, $\gcd$ denotes the greatest common divisor.
(b,c) The full heights of the colored bar outlines represent the total numbers ($N$) of collinear (blue), coplanar (green), and noncoplanar (red) SSGs for each $I_k$. The heights of the filled portions indicate the numbers ($Z$) of those with nonvanishing SIs. The corresponding fractions $Z/N$ are shown explicitly.}
\label{fig:framework}
\end{figure*}

%Topological quantum chemistry (TQC) provides the corresponding framework for nonmagnetic crystalline bands by relating localized orbitals in real space to symmetry representations in momentum space.~\cite{Brad2017N,Cano2018,VergnioryNature2019,CanoBradlyn2021Review} Its extension to MSGs, magnetic topological quantum chemistry (MTQC), established an analogous description of magnetic bands in the relativistic setting.~\cite{Watanabe2018,Elco2021NC,Gao2022,Xu2020Magnetic} Symmetry-based indicators (SIs) complement these approaches by detecting when compatible bands cannot be represented by localized band representations.~\cite{Po2017,TangNatPhys2019,TangNature2019,ZhangNature2019} However, both existing frameworks assume that spin transformations are fixed by spatial operations and therefore do not capture band topology protected by independent spin rotations. TQC adapted to SSGs is required to close this gap.

%{\color{red}
In this work, we have established a generalized magnetic topological quantum chemistry (GMTQC) theory for all 183,498 SSGs, which provides a generalized symmetry framework for magnetic systems beyond conventional MSGs. We derive the coirreps of the $k$-little groups and obtain the complete set of compatibility relations (CRs). We further construct the elementary band corepresentations (EBRs) induced from exponentially localized real-space orbitals on Wyckoff sites, which define the localized band representations (trivial atomic limits) of SSG-symmetric band structures and provide the basis for identifying topological obstructions. For collinear SSGs, we consider $|m|=\tfrac12$ and $|m|=1$ in the double-valued and single-valued settings, respectively, where $m$ denotes the spin projection along the magnetic axis. We have tabulated 22,474/252,584/1,476,226 EBRs for collinear, coplanar, and noncoplanar double-valued SSGs, respectively, and 22,474/381,463/1,980,178 EBRs for their single-valued counterparts. Hereafter, slash-separated counts ($A/B/C$) are reported in the order collinear, coplanar and noncoplanar.

Using these results, we obtain the SIs of topology of magnetic orders in all SSGs. Our framework systematically distinguishes localized band representations from symmetry-indicated topological magnetic bands. % and identifies band conductivities that are incompatible with a localized band representation limit. 
%XXX We find three interest resutles:TO BE UPDATED 
For spinful electrons, we identify 404/6,130/57,464 SSGs with nontrivial SI groups.
% Then, we find 119/2,875/45,064 collinear/coplanar/noncoplanar SSGs containing the disconnected EBR. xxx disconnected EBRs have stable topology without localized Wannier-orbital representations (xxxsi+sixxx), while xxx disconnected EBRs have fragile topology (xxxebr+sixxx).
Then, we find 119/2,875/45,064 SSGs containing disconnected EBRs.
%Among these, 268/4,875/111,728 disconnected EBRs admit CR-compatible decompositions containing blocks with stable topology (nonzero SI), while 688/8,237/46,800 disconnected EBRs admit CR-compatible decompositions containing blocks with fragile topology (zero SI but no nonnegative integer EBR decomposition). Each EBR is counted once within each category, and the two categories can overlap.
Third, we find 634/6,771/28,918 SSGs that can host filling-enforced metals. %(xxxv-cr>v-pxxx).
Finally, by applying our framework to magnetic structures from MAGNDATA, we identify many novel materials, including filling-enforced metals (FEMs), CR-violating enforced semimetals (ESMs),  enforced semimetals with Fermi degeneracy (ESFDs),   and SI-indicated topological magnets (SITMs).
%52 filling-enforced metals (FEMs), 240 enforcedsemimetals with Fermi degeneracy (ESFDs),  341 CR-violating enforced semimetals (ESMs),  and 14 SI-indicated topological magnets (SITMs).}
%totaling 658 magnetic structures.}
The complete representation-theoretic data are made freely available through the Beijing Huairou Symmetry Platform (HSP; https://cmpdc.iphy.ac.cn/hsp/)~\cite{hspsite}. The GMTQC theory serves as a generalization of the MSG framework, providing a foundation for discovering topological electronic and magnon bands in magnetic materials.

\begin{table*}[t]
\caption{\textbf{The summary of (co)representations of site-symmetry groups and $k$-little groups for crystalline space groups (CSGs), magnetic space groups (MSGs), and spin space groups (SSGs).} Throughout this work, we restrict the term “MSGs” to the 1,421 type-I, type-III, and type-IV MSGs, excluding the 230 type-II MSGs. %(see Supplementary Table~\ref{longtab-H1})
We note that the site-symmetry groups of SSGs are isomorphic to crystalline spin point groups (SPGs)~\cite{Litvin1977,Schi2025SP}, rather than the crystalline and magnetic point groups.
Furthermore, the linear coirreps of SSG $k$-little groups are labeled by the projective coirreps of \emph{extended} SPGs, which go beyond the crystalline ones to include noncrystalline ones~\cite{hspsite}.
}
%Since SSGs provide a generalized symmetry framework for magnetic systems beyond conventional MSGs, these MSGs are included in SSG theory. Consequently, the corresponding SSG numbers and international symbols are provided for each of the 1,421 MSGs in TABLE~\ref{longtab-H1}.
\label{tab:local-symmetry-comparison}
\begin{ruledtabular}
\begin{tabular}{lcc}
Group setting & Localized orbitals at Wyckoff sites & Bloch states at $k$ stars \\
& (site-symmetry groups) & ($k$-little groups) \\
\hline
CSGs  (230) & Irreps of crystalline point groups  & Projective irreps of crystalline point groups \\
\hline
MSGs (1,421) & Coirreps of magnetic point groups & Projective coirreps of magnetic point groups \\
\hline
SSGs (183,498) & Coirreps of crystalline spin point groups & Projective coirreps of \emph{extended} SPGs \\
\end{tabular}
\end{ruledtabular}
\end{table*}

\begin{table*}[!t]
\begin{ruledtabular}
\caption{\textbf{Numbers of SSGs with nonvanishing symmetry-based indicators and filling-enforced metallicity.}  We define \(\nu_{\mathrm{CR}}\)  (\(\nu_{\mathrm{BR}}\)) as the greatest common divisor of band connectivity of compatible band structures (elementary band corepresentations), and \(\nu_{\mathrm{P}}\) is the greatest common divisor of Wyckoff multiplicity. 
$\nu_{\rm CR} / \nu_{\rm P}>1$ (\eg $2$) indicates that a filling-enforced metal can exist, where metallicity can be established solely by electron counting based on stoichiometry. $\nu_{\rm CR} / \nu_{\rm BR} <1$ (\eg $\tfrac12$) indicates a nontrivial SI classification without requiring further detailed derivation.
}
\begin{tabular}{lr>{\qquad}rr<{\qquad}|rrr|rr}%\hline\hline
  Setting & SSG type
  & \multicolumn{2}{c|}{Symmetry-based indicators}
  & \multicolumn{3}{c|}{$\nu_{\rm CR} / \nu_{\rm P}$}
  & \multicolumn{2}{c}{$\nu_{\rm CR} / \nu_{\rm BR}$} \\
\cline{3-9}
  & & Trivial & Nontrivial & 2 & 1 & $\tfrac12$ & 1 & $\tfrac12$ \\ \hline
&Collinear
  & 1\,017 & 404 
  & 634 & 787 & 0 & 1\,421 & 0 \\
 Double-valued  & Coplanar 
  & 18\,658 & 6\,130 
  & 6\,771 & 17\,984 & 33 & 24\,751 & 37 \\
& Noncoplanar 
  & 99\,825 & 57\,464 
  & 28\,918 & 122\,208 & 6\,163 & 149\,571 & 7\,718 \\
\hline
&Collinear 
  & 1\,017 & 404 
  & 634 & 787 & 0 & 1\,421 & 0 \\
Single-valued& Coplanar 
  & 18\,558 & 6\,230 
  & 0 & 24\,788 & 0 & 24\,788 & 0 \\
&Noncoplanar 
  & 93\,317 & 63\,972 
  & 0 & 152\,741 & 4\,548 & 152\,741 & 4\,548 \\
\end{tabular}
\label{table:1d}
\label{tab:results-order-classes}
\end{ruledtabular}
\end{table*}

\section{Framework and scope}
Magnetic order gives rise to a rich landscape of unconventional quasiparticles and topological phenomena. A comprehensive understanding of electronic band topology under SSG symmetries remains elusive. In particular, the possibility of realizing spin-polarized Weyl fermions, higher-fold band degeneracies and unconventional magnetic topological insulators with anomalous surface states and distinctive spin textures calls for a unified theoretical framework that extends beyond the 1,421 conventional MSGs (types I, III, and IV). As we know, SSGs provide a generalization of MSGs. In other words, MSGs are encompassed by the SSG framework, either as subgroups or through isomorphic group structures. The SSG numbers corresponding to each MSG are provided in Supplementary Table~\ref{longtab-H1}.

Here we establish GMTQC, providing a systematic framework for understanding and classifying band structure topology across all SSGs. We derive the coirreps at high-symmetry momenta and the complete CRs governing momentum-space band connectivity, together with the EBRs induced from localized orbitals in real space, as shown in Fig.~\ref{fig:framework}(a). By unifying these momentum- and real-space descriptions, we establish the equality $d_{\mathrm{CR}}=d_{\mathrm{BR}}$, derive the SIs, and obtain explicit SI formulas. Our framework provides a foundation for the systematic discovery and classification of unconventional topological phases in magnetically ordered materials, including those beyond the reach of conventional MSG analysis.

%GMTQC combines momentum-space constraints on band connectivity with the real-space construction of band representations in Fig.~\ref{fig:framework}(a). In momentum space, coirreps label Bloch states at high-symmetry wave vectors, while CRs determine how their multiplicities must match along connecting lines and planes. In real space, site corepresentations ($\rho_i$) specify the symmetry of localized orbitals at Wyckoff positions ($\bf q$). We refer to this infinite-dimensional representation as a band representation (BR) $\rho_{iG}$  induced in the SSG G by the representation $\rho_i$ of $G_{\bf q}$: $\rho_{iG}=\rho_i\uparrow G$. Here, $\rho_i$ denotes an irreducible (co)representation of the site-symmetry group $G_{\mathbf q}$.The Fourier transform of this representation gives the $k$-dependent matrix representation of all symmetry elements. This representation can then be restricted to representations of the little group of each $k$. Inducing these site corepresentations to the full SSG gives BRs throughout the entire Brillouin zone, with EBRs providing the building blocks of the real-space localized description. 

First, for each SSG, we derive the $k$ stars in the Brillouin zone and systematically tabulate the character tables of the coirreps $\gamma_{j}$ of the corresponding little groups in momentum space. $\gamma_{j}$ are projective representations of the \emph{extended} SPGs, which go beyond the crystalline SPGs considered in Refs.~\cite{Litvin1977,Schi2025SP} to include noncrystalline SPGs, as summarized in Table~\ref{tab:local-symmetry-comparison}. The character table and analytical matrix representations of the coirreps are presented in Beijing HSP~\cite{hspsite}.
%These coirreps $\gamma_{j}$ provide the fundamental symmetry labels for Bloch states at high-symmetry momenta. 
We not only identify the highest-fold excitations with degeneracies of 12, 16, and 16 in collinear, coplanar, and noncoplanar SSGs, respectively, but also elucidate their underlying physics through analytical \(k\cdot p\) models, revealing spin-1 Dirac-like, generalized Dirac, and spin-3/2 Dirac-like excitations, respectively. 

Second, using a graph-theoretical construction~\cite{Vergniory2017,Bradlyn2018Graph}, we determine the minimal set of $k$-paths connecting the maximal high-symmetry $k$ points and derive the CRs. The CRs specify how coirreps at high-symmetry momenta must connect and subduce along the intervening high-symmetry $k$-lines. Consequently, any isolated set of bands that is separated by energy gaps from the remaining bands throughout the Brillouin zone must satisfy these CRs, providing the fundamental momentum-space constraints on SSG-symmetric band structures.
Let $\nu_{\mathrm{CR}}$ and $\nu_{\mathrm{P}}$ denote the filling moduli determined by the CRs and Wyckoff multiplicities, respectively. SSGs with $\nu_{\mathrm{CR}}>\nu_{\mathrm{P}}$ tabulated in Table~\ref{tab:results-order-classes} can host FEMs, where filling-enforced metallicity can be established solely by electron counting based on stoichiometry, without requiring electronic structure calculations~\cite{Watanabe2016Filling}.
%The latter constrains the electron counts allowed by stoichiometry without assuming an insulating state or a localized Wannier description.

Third, we construct the full set of EBRs in real space. A band representation (BR) is induced from a symmetry-allowed localized orbital transforming under a coirrep of the site-symmetry group associated with a Wyckoff position. EBRs are the building blocks of BRs~\cite{Cano2018,Song2020Science}. In an SSG, the site-symmetry groups are isomorphic to crystalline SPGs in Table~\ref{tab:local-symmetry-comparison}.
In this work, we construct the complete set of EBRs for all SSGs and obtain a total of 1,751,284 (2,384,115) EBRs in the double-valued (single-valued) setting.
Early studies~\cite{Zak1981,Zak1982,Michel2001} assumed that all EBRs are connected and cannot be decomposed into disconnected sets of bands satisfying the CRs. However, this assumption does not hold in general~\cite{Cano2018Disconnected}. Here, we systematically investigate disconnected EBRs across all SSGs, which can give rise to either fragile or stable topology. We tabulate 48,058 SSGs in Supplementary Table~\ref{tab:disconnected-ebr-double}, which admit disconnected EBRs in the double-valued setting (see the corresponding single-valued results in Supplementary Table~\ref{tab:disconnected-ebr-single}).

%Following the symmetry-based ($k$-coirreps) description, a band vector can be characterized by the set of nonnegative integer $n=\{n_k^\alpha\}$ that count the number of time an coirrep $\rho_k^\alpha$ appears. Every EBR satisfies the CRs. This inclusion allows compatible band vectors to be classified modulo integer combinations of band representations. A violation of compatibility enforces a connection between the proposed occupied bands and unoccupied bands, enabling an ESM with crossing points around the Fermi level . 

Finally, using the CRs and BRs established within our GMTQC framework, we demonstrate that \(d_{\mathrm{CR}}=d_{\mathrm{BR}}\) holds for every SSG, where \(d_{\mathrm{CR}}\) and \(d_{\mathrm{BR}}\) denote the ranks of the free Abelian groups $\{\mathrm{CR}\}$ and $\{\mathrm{BR}\}$, generated by the compatible band vectors and the BRs, respectively.
This rank equality is an outcome of the derivations, not an assumption of the construction. Therefore, we conclude that the SI group is \emph{finite} for all 183,498 SSGs. 
The SI classifications in the double-valued setting are obtained by $X^{\rm SSG}=\{\rm CR\}/\{\rm BR\}$, as summarized in Table~\ref{tab:results-double-indicator-distribution} (see the single-valued results in Supplementary Table~\ref{tab:results-single-indicator-distribution}). The detailed SSGs with nontrivial SIs are presented in Supplementary Tables~\ref{tab:collinear-double-indicators}--\ref{tab:noncoplanar-single-indicators}. We find that 63,998 double-valued and 70,606 single-valued SSGs possess nontrivial SI groups, as shown by the heights of the filled boxes in Fig.~\ref{fig:framework}(b,c). The corresponding SI formulas are obtained simultaneously using the Smith normal form~\cite{Elcoro2020Smith}. One can find details of these derivations of GMTQC and SI classification in Sec.~\ref{app:symmetries-and-methods} of the Supplementary Materials. The full characterization of SSGs is provided in Supplementary Tables~\ref{tab:characterization-collinear-double}--\ref{tab:characterization-noncoplanar-single}.

\begin{table}[!t]
\begin{ruledtabular}
	\caption{\textbf{All kinds of symmetry-based indicators of electronic band structures in the double-valued SSGs.}}
%The total numbers of SSGs corresponding to each nontrivial SI group in TABLE~\ref{tab:results-order-classes} are summarized. The detailed international symbols and serial numbers of these SSGs are provided in Tables~\ref{tab:collinear-double-indicators}, \ref{tab:coplanar-double-indicators}, and~\ref{tab:noncoplanar-double-indicators} of the SM for collinear, coplanar, and noncoplanar SSGs, respectively.
\begin{tabular}{crrr}%\hline\hline
 SI  & \multicolumn{3}{c}{Number of spin space groups} \\ 
 \cline{2-4}
($\ZSSG$) & collinear& coplanar & noncoplanar \\ \hline
$\mathbb{Z}_{2}$ & 241 & 5\,136 & 41\,045 \\
$\mathbb{Z}_{3}$ & 0 & 36 & 1\,617 \\
$\mathbb{Z}_{4}$ & 0 & 53 & 1\,556 \\
$\mathbb{Z}_{6}$ & 0 & 24 & 443 \\
$\mathbb{Z}_{8}$ & 0 & 3 & 17 \\
$\mathbb{Z}_{12}$ & 0 & 3 & 132 \\
$(\mathbb{Z}_{2})^{2}$ & 111 & 608 & 8\,442 \\
$\mathbb{Z}_{2}\times\mathbb{Z}_{4}$ & 10 & 89 & 1\,116 \\
$\mathbb{Z}_{2}\times\mathbb{Z}_{6}$ & 0 & 3 & 30 \\
$\mathbb{Z}_{2}\times\mathbb{Z}_{8}$ & 0 & 2 & 6 \\
$\mathbb{Z}_{2}\times\mathbb{Z}_{12}$ & 0 & 0 & 108 \\
$(\mathbb{Z}_{3})^{2}$ & 0 & 8 & 199 \\
$\mathbb{Z}_{3}\times\mathbb{Z}_{6}$ & 0 & 4 & 160 \\
$(\mathbb{Z}_{4})^{2}$ & 0 & 2 & 221 \\
$\mathbb{Z}_{4}\times\mathbb{Z}_{8}$ & 0 & 1 & 17 \\
$(\mathbb{Z}_{6})^{2}$ & 0 & 0 & 48 \\
$\mathbb{Z}_{6}\times\mathbb{Z}_{12}$ & 0 & 4 & 5 \\
$(\mathbb{Z}_{8})^{2}$ & 0 & 0 & 1 \\
$(\mathbb{Z}_{12})^{2}$ & 0 & 0 & 1 \\
$(\mathbb{Z}_{2})^{3}$ & 23 & 130 & 1\,397 \\
$(\mathbb{Z}_{2})^{2}\times\mathbb{Z}_{4}$ & 0 & 7 & 504 \\
$(\mathbb{Z}_{2})^{2}\times\mathbb{Z}_{6}$ & 0 & 0 & 2 \\
$(\mathbb{Z}_{2})^{2}\times\mathbb{Z}_{8}$ & 0 & 0 & 34 \\
$(\mathbb{Z}_{2})^{2}\times\mathbb{Z}_{12}$ & 0 & 0 & 4 \\
$\mathbb{Z}_{2}\times\mathbb{Z}_{4}\times\mathbb{Z}_{8}$ & 0 & 2 & 1 \\
$(\mathbb{Z}_{3})^{3}$ & 0 & 0 & 79 \\
$(\mathbb{Z}_{4})^{3}$ & 0 & 0 & 100 \\
$(\mathbb{Z}_{6})^{3}$ & 0 & 0 & 62 \\
$(\mathbb{Z}_{8})^{3}$ & 0 & 0 & 2 \\
$(\mathbb{Z}_{12})^{3}$ & 0 & 0 & 2 \\
$(\mathbb{Z}_{2})^{4}$ & 6 & 1 & 61 \\
$(\mathbb{Z}_{2})^{3}\times\mathbb{Z}_{4}$ & 7 & 14 & 46 \\
$(\mathbb{Z}_{2})^{2}\times(\mathbb{Z}_{4})^{2}$ & 2 & 0 & 0 \\
$(\mathbb{Z}_{2})^{5}$ & 0 & 0 & 4 \\
$(\mathbb{Z}_{2})^{4}\times\mathbb{Z}_{4}$ & 0 & 0 & 2 \\
$(\mathbb{Z}_{2})^{6}$ & 3 & 0 & 0 \\
$(\mathbb{Z}_{2})^{6}\times(\mathbb{Z}_{4})^{2}$ & 1 & 0 & 0 \\
\hline
Total: 37& 404 & 6\,130 & 57\,464 \\
\end{tabular}
\label{tab:results-double-indicator-distribution}
\end{ruledtabular}
\end{table}

\begin{table*}[t]
\caption{\textbf{Maximal high-degeneracy excitations of SSGs in momentum space.}
We tabulate all twelvefold corepresentations in collinear SSGs,
sixteenfold corepresentations in coplanar SSGs and sixteenfold corepresentations
in noncoplanar SSGs, corresponding to the maximal band degeneracies in each
magnetic class. Here we list the SSG international symbol and serial number, the
specific momentum and the corresponding coirrep of the $k$-little group. Here,
$n_{\mathrm{sv}}$ and $n_{\mathrm{dv}}$ denote the numbers of coirreps in the single- and double-valued settings, respectively. The analytical matrix representations of the coirreps are available on the HSP website~\cite{hspsite}.}
\label{tab:maximal-degeneracies}
\tablefont
\begin{ruledtabular}
\begin{tabular}{llclll}
SSG international symbol & SSG serial number & $d$ & $\mathbf k_0$
& \shortstack{Single-valued\\$n_{\mathrm{sv}}$: coirreps}
& \shortstack{Double-valued\\$n_{\mathrm{dv}}$: coirreps} \\
\hline
$\mathrm{I}^{m,m,m}\overline{4}^{m}3^{1}m^{m}(C_s^{\mathrm I})$ & 217.2.1.2.L & 12 & $R:\,(\tfrac12,\tfrac12,\tfrac12)$ & $1:\,R_{8}(1)$ & $1:\,R_{11}^{d}(\tfrac12)$ \\
$\mathrm{P}^{1,1,1}n^{m}\overline{3}^{m}n^{1}(C_s^{\mathrm I})$ & 222.1.2.1.L & 12 & $R:\,(\tfrac12,\tfrac12,\tfrac12)$ & $1:\,R_{6}(1)$ & $1:\,R_{9}^{d}(\tfrac12)$ \\
$\mathrm{P}^{1,1,1}m^{m}\overline{3}^{m}n^{1}(C_s^{\mathrm I})$ & 223.1.2.1.L & 12 & $R:\,(\tfrac12,\tfrac12,\tfrac12)$ & $1:\,R_{6}(1)$ & $1:\,R_{9}^{d}(\tfrac12)$ \\
$\mathrm{I}^{m,m,m}m^{m}\overline{3}^{m}m^{m}(C_s^{\mathrm I})$ & 229.2.1.2.L & 12 & $R:\,(\tfrac12,\tfrac12,\tfrac12)$ & $1:\,R_{8}(1)$ & $1:\,R_{11}^{d}(\tfrac12)$ \\
$\mathrm{I}^{m,m,m}m^{1}\overline{3}^{1}m^{m}(C_s^{\mathrm I})$ & 229.2.1.3.L & 12 & $R:\,(\tfrac12,\tfrac12,\tfrac12)$ & $1:\,R_{8}(1)$ & $1:\,R_{11}^{d}(\tfrac12)$ \\
$\mathrm{I}^{1,1,1}a^{m}\overline{3}^{m}d^{1}(C_s^{\mathrm I})$ & 230.1.2.1.L & 12 & $H:\,(\tfrac12,\tfrac12,\tfrac12)$ & $1:\,H_{6}(1)$ & $1:\,H_{9}^{d}(\tfrac12)$ \\
\hline
$\mathrm{P}^{m,m,1}4^{m}/m^{2}c^{1}c^{m}(C_{4v}^{\mathrm{II}})$ & 124.4.2.4.P & 16 & $A:\,(\tfrac12,\tfrac12,\tfrac12)$ & $0$ & $1:\,A_{2}^{d}$ \\
$\mathrm{P}^{m,m,1}4_2^{m}/m^{1}m^{2}c^{m}(C_{4v}^{\mathrm{II}})$ & 131.4.2.2.P & 16 & $A:\,(\tfrac12,\tfrac12,\tfrac12)$ & $0$ & $1:\,A_{2}^{d}$ \\
$\mathrm{I}^{m_{d_+},m_{d_+},m_{d_-}}4^{4_z}/m^{1}c^{m_x}m^{m_{d_+}}(C_{4v}^{\mathrm{II}})$ & 140.4.2.8.P & 16 & $A:\,(\tfrac12,\tfrac12,0)$ & $0$ & $1:\,A_{2}^{d}$ \\
$\mathrm{I}^{m,m,m}4^{m}/m^{2}c^{m}m^{1}(C_{4v}^{\mathrm{II}})$ & 140.4.2.10.P & 16 & $A:\,(\tfrac12,\tfrac12,0)$ & $0$ & $1:\,A_{2}^{d}$ \\
\hline
$\mathrm{P}^{m,m,\overline{1}}4^{m}/m^{\overline{1}}m^{\overline{1}}m^{2}(D_{4h}^{\mathrm{III}})$ & 123.8.2.37 & 16 & $A:\,(\tfrac12,\tfrac12,\tfrac12)$ & $0$ & $1:\,A_{3}^{d}$ \\
$\mathrm{P}^{2,2,\overline{1}}4^{m}/m^{\overline{1}}m^{\overline{1}}m^{2}(D_{4h}^{\mathrm{III}})$ & 123.8.2.38 & 16 & $A:\,(\tfrac12,\tfrac12,\tfrac12)$ & $0$ & $1:\,A_{3}^{d}$ \\
$\mathrm{P}^{2,2,\overline{1}}4^{2}/m^{2}m^{2}m^{2}(D_{4h}^{\mathrm{III}})$ & 123.8.2.47 & 16 & $A:\,(\tfrac12,\tfrac12,\tfrac12)$ & $0$ & $1:\,A_{3}^{d}$ \\
$\mathrm{P}^{m,m,\overline{1}}4^{2}/m^{2}m^{2}m^{2}(D_{4h}^{\mathrm{III}})$ & 123.8.2.48 & 16 & $A:\,(\tfrac12,\tfrac12,\tfrac12)$ & $0$ & $1:\,A_{3}^{d}$ \\
$\mathrm{P}^{m,m,m}4^{m}/m^{m}m^{\overline{1}}m^{2}(D_{4h}^{\mathrm{III}})$ & 123.8.2.65 & 16 & $A:\,(\tfrac12,\tfrac12,\tfrac12)$ & $0$ & $1:\,A_{3}^{d}$ \\
$\mathrm{P}^{2,2,m}4^{m}/m^{m}m^{\overline{1}}m^{2}(D_{4h}^{\mathrm{III}})$ & 123.8.2.66 & 16 & $A:\,(\tfrac12,\tfrac12,\tfrac12)$ & $0$ & $1:\,A_{3}^{d}$ \\
$\mathrm{P}^{2,2,m}4^{2}/m^{2}m^{1}m^{2}(D_{4h}^{\mathrm{III}})$ & 123.8.2.75 & 16 & $A:\,(\tfrac12,\tfrac12,\tfrac12)$ & $0$ & $1:\,A_{3}^{d}$ \\
$\mathrm{P}^{m,m,m}4^{2}/m^{2}m^{1}m^{2}(D_{4h}^{\mathrm{III}})$ & 123.8.2.76 & 16 & $A:\,(\tfrac12,\tfrac12,\tfrac12)$ & $0$ & $1:\,A_{3}^{d}$ \\
$\mathrm{P}^{m,m,m}\overline{4}^{2}3^{3}m^{2}(O_h^{\mathrm{III}})$ & 215.8.6.2 & 16 & $R:\,(\tfrac12,\tfrac12,\tfrac12)$ & $1:\,R_{3}$ & $1:\,R_{5}^{d}$ \\
$\mathrm{P}^{m,m,m}m^{1}\overline{3}^{3}m^{2}(O_h^{\mathrm{III}})$ & 221.8.6.2 & 16 & $R:\,(\tfrac12,\tfrac12,\tfrac12)$ & $1:\,R_{3}$ & $1:\,R_{6}^{d}$ \\
$\mathrm{P}^{m,m,m}m^{\overline{1}}\overline{3}^{\overline{3}}m^{2}(O_h^{\mathrm{III}})$ & 221.8.6.3 & 16 & $R:\,(\tfrac12,\tfrac12,\tfrac12)$ & $1:\,R_{3}$ & $1:\,R_{6}^{d}$ \\
$\mathrm{F}^{2,2,2}m^{\overline{1}}\overline{3}^{\overline{3}^{-1}}c^{m}(O_h^{\mathrm{III}})$ & 226.4.12.1 & 16 & $R:\,(\tfrac12,\tfrac12,\tfrac12)$ & $1:\,R_{2}$ & $1:\,R_{5}^{d}$ \\
$\mathrm{F}^{2,2,2}m^{m}\overline{3}^{\overline{3}^{-1}}c^{m}(O_h^{\mathrm{III}})$ & 226.4.12.3 & 16 & $R:\,(\tfrac12,\tfrac12,\tfrac12)$ & $1:\,R_{2}$ & $1:\,R_{5}^{d}$ \\
\end{tabular}
\end{ruledtabular}
\end{table*}

\section{results and symmetry analysis}
%\section{symmetry analysis in $k\cdot p$ or tight-binding models}
\subsection{Maximal high-degeneracy excitations}
Following the systematic derivation of the little-group coirreps for all SSGs within the GMTQC framework, we identify the maximal band degeneracies across three classes of SSGs in Table~\ref{tab:maximal-degeneracies}. For double-valued corepresentations, we find that the maximal band degeneracy in collinear magnets is twelvefold, consistent with previous studies~\cite{Chen2025N}. However, the analytical descriptions and underlying physical nature of these twelvefold excitations remain elusive.
In addition, we uncover sixteenfold degeneracies as the highest attainable in both coplanar and noncoplanar magnetic configurations. To elucidate their characteristic dispersions and underlying physics, we derive analytical $\mathbf{k}\cdot\mathbf{p}$ Hamiltonians in Eq.~(\ref{eq:hkp}) for three representatives: $H_{12}(\mathbf{k})$, associated with the $R_{11}^{d}(\tfrac12)$ coirrep at the $R$ point of collinear SSG $\mathrm{I}^{m,m,m}m^{m}\overline{3}^{m}m^{m}(C_s^{\mathrm I})$ (No.229.2.1.2.L) (termed the \emph{twelvefold spin-1 Dirac-like} excitation); $H_{16}^{\mathrm{gen}}(\mathbf{k})$, associated with the $A_{2}^{d}$ at the $A$ point of coplanar SSG $\mathrm{I}^{m,m,m}4^{m}/m^{2}c^{m}m^{1}(C_{4v}^{\mathrm{II}})$ (No.140.4.2.10.P) (termed the \emph{sixteenfold generalized Dirac} excitation); and $H_{16}^{3/2}(\mathbf{k})$, associated with the $R_{6}^{d}$ corepresentation at the $R$ point of noncoplanar SSG $\mathrm{P}^{m,m,m}m^{1}\overline{3}^{3}m^{2}(O_h^{\mathrm{III}})$ (No.221.8.6.2) (termed the \emph{sixteenfold spin-3/2 Dirac-like} excitation). These Hamiltonians take the following block-diagonal forms:
\begin{equation}
\begin{aligned}
H_{12}(\mathbf{k})&=v\,\mathrm{diag}(D_1,D_1),\\
H_{16}^{\mathrm{gen}}(\mathbf{k})&=v\,\mathrm{diag}(D_{\tfrac12},-D_{\tfrac12},D_{\tfrac12},-D_{\tfrac12}),\\
H_{16}^{3/2}(\mathbf{k})&=v\,\mathrm{diag}(D_{3/2},D_{3/2}),
\end{aligned}
\label{eq:hkp}
\end{equation}
where
\[
D_j(\mathbf{k})=
\begin{pmatrix}
A_j(\mathbf{k})&\alpha B_j(\mathbf{k})\\
\alpha B_j^\dagger(\mathbf{k})&-A_j(\mathbf{k})
\end{pmatrix},
\]
with $(A_1,B_1)=(T,V_1)$, $(A_{1/2},B_{1/2})=(W,V_2)$ and $(A_{3/2},B_{3/2})=(Q,V_3)$. Here, $T=\mathbf{k}\cdot\mathbf S_1$, $W=\mathbf{k}\cdot\mathbf S_{1/2}$ and $Q=\mathbf{k}\cdot\mathbf S_{3/2}$ describe the underlying spin-$j$ Weyl sectors, whereas $V_1$, $V_2$ and $V_3$ characterize their momentum-dependent hybridization, controlled by $\alpha$. 
That is why they are termed the \emph{spin-1 Dirac-like} excitation, the \emph{generalized Dirac} excitation, and the \emph{spin-3/2 Dirac-like} excitation, respectively. More details are provided in Sec.~\ref{app:high-degeneracy-kp} of the Supplementary Materials.

\subsection{SSG-indicated doubled Weyl points}
The 1,421 collinear SSGs can be classified into 230 ferromagnetic (FM) SSGs and 1,191 antiferromagnetic (AFM) SSGs. For the 230 FM SSGs, the spin-up and spin-down sectors are decoupled. Within each spin sector, the antiunitary symmetry \(\{TC_{2x}^{s}|| E|\boldsymbol{0}\}\), which squares to \(+1\), acts as an effective spinless time-reversal symmetry. Consequently, the SI classification of each spin sector is identical to that of the corresponding spinless system with type-I MSG symmetry. The SI group of an FM SSG is therefore the direct product of two identical SI groups of the corresponding spinless MSG.
By contrast, for the 1,191 collinear AFM SSGs, the SI groups are identical to those of the corresponding spinless type-III or type-IV MSGs within a single spin sector. The SI formulas for spinless systems~\cite{Song2018PRX} have been used to screen collinear magnets for nontrivial band topology~\cite{Huan2026arXiv}.

The 1,191 collinear AFM SSGs can be further divided into 252 \(PT\)-symmetric AFMs, 517 \(\tau T\)-symmetric AFMs, and 422 altermagnets. Remarkably, we find that the three cases impose distinct constraints on Weyl points in the spin sectors. In the \(PT\)-symmetric case, symmetry-related Weyl points in opposite spin sectors have opposite chiralities at the same momentum, forming Dirac points. In the \(\tau T\)-symmetric case, Weyl points related by the spin–translation symmetry \(\{C_{2x}^{s}|| E|\boldsymbol{\tau}\}\) have the same chirality at the same momentum, forming fourfold-degenerate doubled Weyl points carrying a total chiral charge of \(|C|=2\). These doubled Weyl points remain robust against spin–orbit coupling (SOC), which lifts their fourfold degeneracy and splits them into two Weyl points of the same chirality. These statements about annihilation and doubling also apply to topological nodes with higher Chern numbers. In the altermagnetic case, symmetry-related Weyl points in opposite spin sectors do not coincide at the same momentum, resulting in spin splitting in altermagnets. In certain cases, the resulting nontrivial Weyl phases can be diagnosed by nonvanishing SIs of the corresponding \(\tau T\)-symmetric AFM SSGs (see examples in Sec.~\ref{app:doubled-weyl-model} of the Supplementary Materials).

\begin{figure*}[t]
\centering
\includegraphics[width=\textwidth]{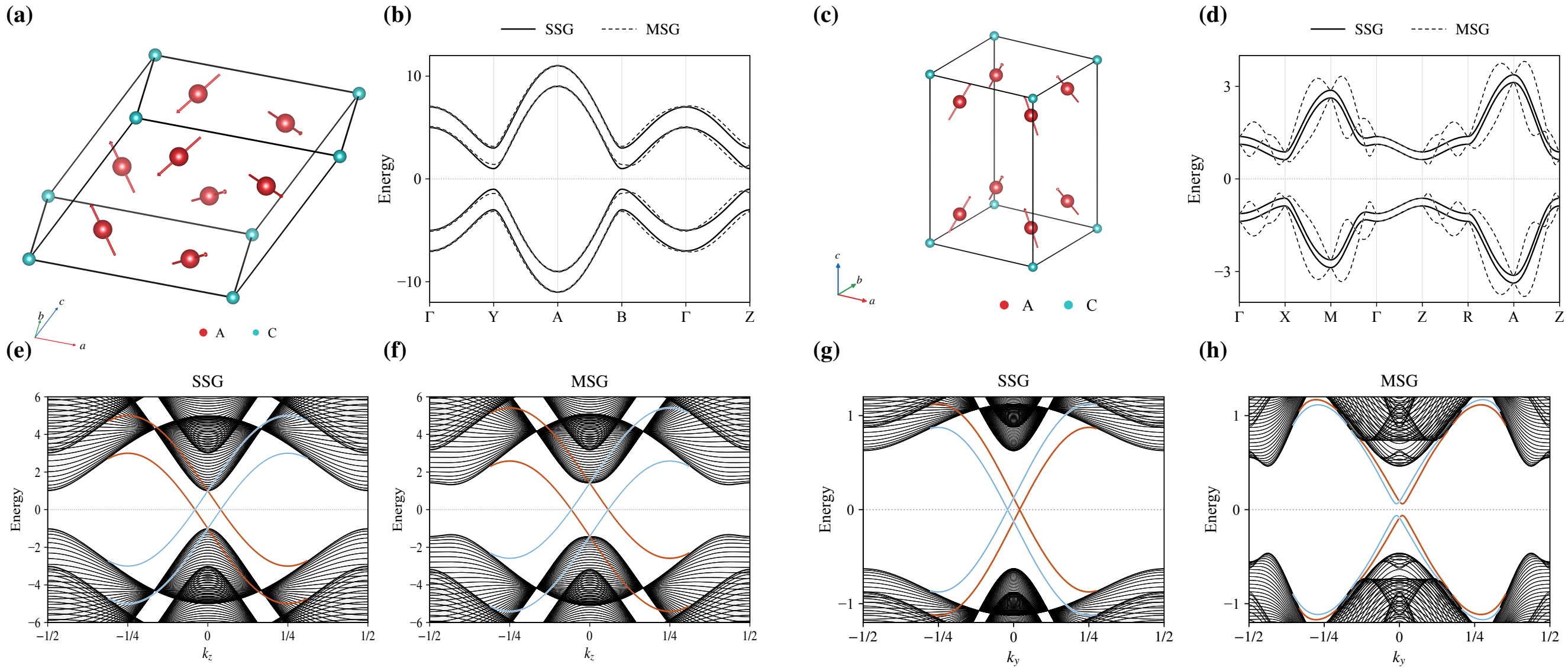}
\caption{\textbf{(a,b,e,f) SSG-indicated stable topology in SSG
$\mathrm{P}^{1,1,1}2^2/m^1(\mathrm{C}_2^{\mathrm{III}})$.}
(a) The spin configuration of the SSG, with magnetic sites occupying two inequivalent $2m$ Wyckoff positions.
(b) The band structure of the model in Eq.~(\ref{eq:tbcaseone})
with the parameters: $\lambda=\epsilon=2$, $\delta=1$.
Solid and thin dashed curves correspond to the SSG ($\eta=0$) and MSG ($\eta=1$) cases, respectively.
%Red and blue indicate the $O_1$ eigenvalues $+i$ and $-i$,respectively, at the high-symmetry points and along $\Gamma$--$Y$.
(e,f) The (100) surface states in the SSG ($\eta=0$) and MSG ($\eta=1$) cases, respectively.
Orange and light-blue solid curves denote
states localized on the two opposite surfaces, while black curves
show the projected bulk bands.
The (100)-surface spectra are plotted along $k_z$ for $k_y=0$.
\textbf{(c,d,g,h) SSG-indicated weak topology in SSG
$\mathrm{P}^{1,1,1}4^4/m^1(\mathrm{C}_4^{\mathrm{III}})$.}
(c) The spin configuration of the SSG, with magnetic sites
occupying the $8l$ WP.
(d) The band structure of the model in Eq.~(\ref{eq:tbcasetwo})
with the parameters: $b=0.125$, $\lambda=0.25$, $\delta=0.0625$.
Solid and thin dashed curves correspond to the SSG ($\eta=0$) and MSG ($\eta=1$) cases, respectively.
(g,h) The (100) surface states in the SSG ($\eta=0$) and MSG ($\eta=1$) cases, respectively.
Orange and light-blue solid curves denote
states localized on the two opposite surfaces, while black curves
show the projected bulk bands.
The (100)-surface spectra are plotted along $k_y$ for $k_z=0$.}
\label{fig:tbcaseone}
\label{fig:tbcasetwo}
\end{figure*}

\subsection{SSG-indicated stable topology}
SSG-indicated stable topology is invisible to MSG-based SIs but can be diagnosed by SSG-based SIs. Here, we take SSG $\mathrm{P}^{1,1,1}2^2/m^1(\mathrm{C}_2^{\mathrm{III}})$ (No.~10.1.2.2) as a representative. The generators of the SSG are $\mathcal{C}_{2y}=\{C_{2y}^{s}||C_{2y}|\bm0\}$ and $\mathcal{M}_{y}=\{E^s||M_y|\bm0\}$ (mirror), where the superscript $s$ denotes an operation in spin space.
By coupling with noncoplanar magnetism in Fig.~\ref{fig:tbcaseone}(a), the tight-binding (TB) Hamiltonian and symmetry matrices are
\begin{equation}\begin{aligned}
% \begin{widetext}
% \begin{equation}\begin{gathered}
&D(\mathcal{C}_{2y})=\tau_z\otimes(i\sigma_y),\qquad D(\mathcal{M}_{y})=\tau_z\otimes\sigma_0\\
&H_4({\bf k})=\delta\tau_z\sigma_0+4\sin k_x\tau_0\sigma_x
+\epsilon\sin k_y\tau_x\sigma_x-4\sin k_z\tau_0\sigma_z
\\&\quad{}\quad{}\quad{}\quad{}+[4\cos(k_x)+4\cos(k_z)-4+\lambda\cos(k_y)]\tau_0\sigma_y.
% \end{gathered}\label{eq:tbcaseone}\end{equation}
% \end{widetext}
\end{aligned}
\label{eq:tbcaseone}
\end{equation}
The Pauli matrices $\tau_i$ and $\sigma_i$ act on the orbital and spin degrees of freedom, respectively.
Here, the first term is the spin-independent orbital-energy term, whereas the others collect the spin-dependent onsite and hopping terms.
%where tensor-product signs are suppressed, $\lambda=\epsilon=2$, and $\delta=1$.Momenta are expressed in reciprocal-lattice units, and energies are measured in units of $\delta$.
At half filling, the two occupied bands are well separated from the two unoccupied bands throughout the Brillouin zone.
The SIs of this double-valued SSG are obtained as $(\mathbb Z_2)^3$,
\begin{equation}
(z^+_{2m,0},z^-_{2m,0},z^+_{2m,\pi})
=(C^+_{m,0},C^-_{m,0},C^+_{m,\pi})\pmod{2},
\label{eq:z3}
\end{equation}
where $C^\pm_{m,0}$ and $C^\pm_{m,\pi}$ are the Chern numbers in the mirror sectors with eigenvalues $\pm1$ on the planes $k_y=0$ and $k_y=\pi$, respectively.
Hereafter, the $\bmod\,n$ notation will be omitted for $\mathbb Z_n$ indicators on the right-hand sides of the equations for simplicity.
In this TB model of Fig.~\ref{fig:tbcaseone}(a), we obtain $(z^+_{2m,0},z^-_{2m,0},z^+_{2m,\pi})=(1,1,1)$.
Explicitly, both mirror sectors have Chern number $-1$ on each of the planes $k_y=0,\pi$, giving a total Chern number of $C_{k_y=0}=C^+_{m,0}+C^-_{m,0}=-2$ on the $k_y=0$ plane.

%不要随意全部替换。
Once the spin-rotation axis of $C_{2y}^{s}$ is fixed to be parallel to the spatial rotation axis in $C_{2y}$, the resulting MSG in the presence of SOC is $P2$ (No.~3.1.8).
This reduction is implemented by $H_{4,\mathrm{SOC}}(\bm k)=H_4(\bm k)+\eta\tau_y\sigma_z$.
The added term preserves $\mathcal{C}_{2y}$ and breaks $\mathcal{M}_{y}$.
The double-valued SI group~\cite{Peng2022PRB} of MSG $P2$ is $\mathbb Z_2$, $z_{2C}=C_{k_y=0}=0$. The nonzero Chern number and the two propagating boundary branches on each (100) surface survive SOC in Fig.~\ref{fig:tbcaseone}(e,f), although the MSG SI vanishes.
This SSG-indicated topology is stable against SOC, which can be diagnosed by the SSG SIs but missed by the MSG SI.

%把图加上，把tb参数放caption中。

\begin{figure*}[t]
\centering
\includegraphics[width=\textwidth]{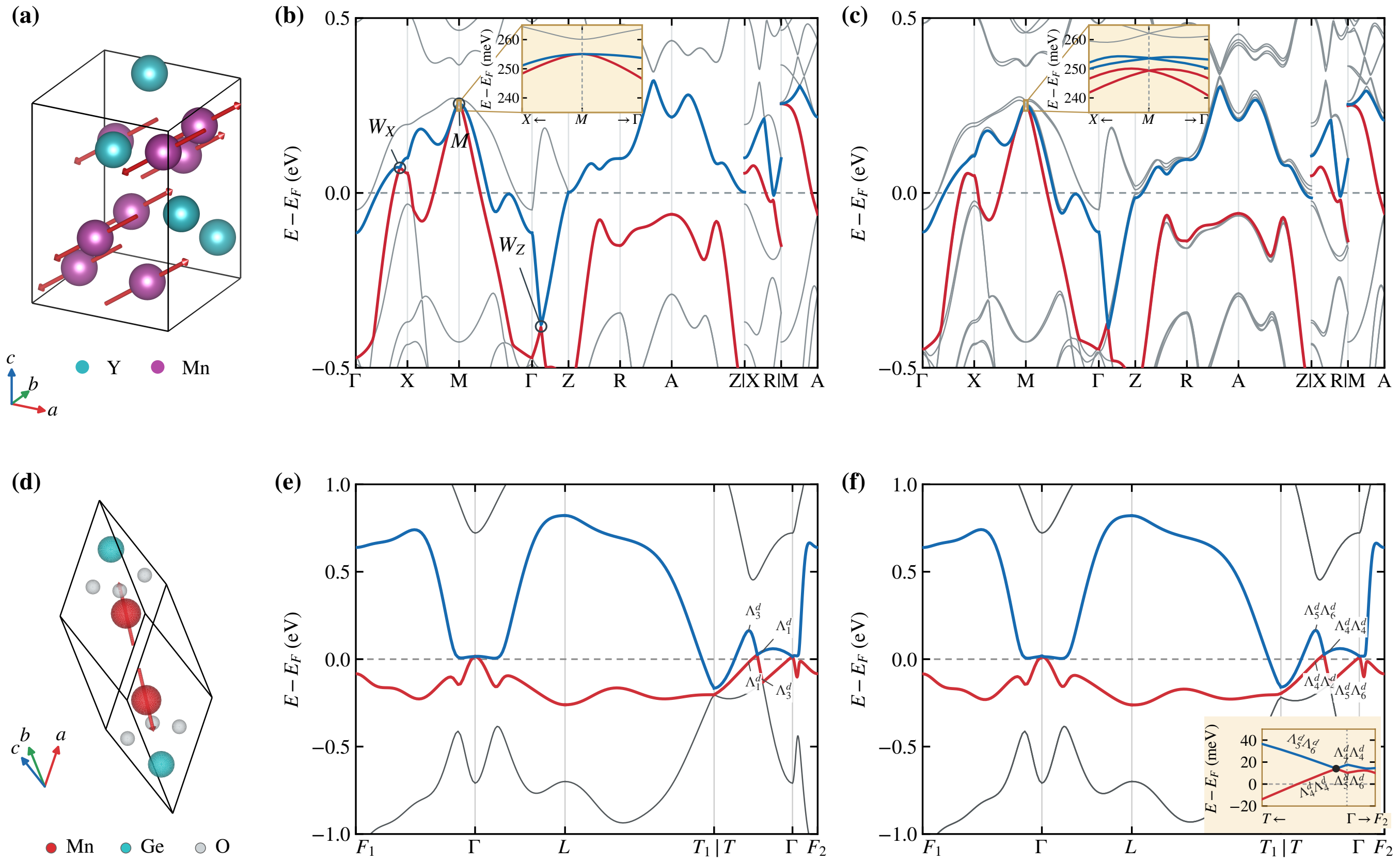}
\caption{\textbf{Doubled $C=2$ Weyl excitations in collinear antiferromagnetic YMn$_2$ and
Dirac excitations with $C=\pm 2$ in MnGeO$_3$.}
(a) Magnetic structure of YMn$_2$ in the magnetic primitive
cell. Cyan and purple spheres denote Y and Mn, respectively;
red arrows show the Mn magnetic moments.
(b,c) Band structures without and with SOC, respectively,
on the same momentum path.
Red and blue curves highlight the highest valence and lowest
conduction bands, and gray curves show the remaining bands.
The insets enlarge the dispersion near $M$ along
$X$--$M$--$\Gamma$; the shaded boxes indicate the corresponding
ranges in the main panels.
The two spin sectors have identical energies in (b) and are
represented by a single set of curves.
The marked fourfold crossing at $M=(\tfrac12,\tfrac12,0)$ has quadratic
in-plane and linear out-of-plane dispersion, with
$C_\uparrow=C_\downarrow=+2$ and total charge $C=+4$.
$W_X$ and $W_Z$ mark the additional fourfold linear Weyl
points at $(0,0.43,0)$ on $\Gamma$--$X$ and $(0,0,0.12)$ on
$\Gamma$--$Z$, respectively, each with total charge $C=+2$. In addition, eight symmetry-related fourfold Weyl points with
$C=-2$ are located on the $k_x=0$ and $k_y=0$ planes, away
from the high-symmetry lines.
(d) Magnetic primitive cell of MnGeO$_3$; red arrows indicate the Mn moment directions.
(e,f) Band dispersions without and with SOC, respectively. Red and blue highlight the nominal valence and conduction doublets, and gray denotes the remaining bands.
The spin-up and spin-down branches in (e) are degenerate throughout the Brillouin zone owing to $\{\mathcal{T}||P|\mathbf{0}\}$ symmetry and are represented by a single set of solid curves.
The inset in (f) shows an enlarged view of the bands on the opposite side of $\Gamma$ along the threefold axis and the adjacent $\Gamma$--$F_2$ segment.
Its arrows indicate directions beyond the displayed interval; the two choices of $T$ are reciprocal-lattice-equivalent boundary points. Labels identify the crossing corepresentations, with the superscript $d$ denoting double-valued representations. Energies are relative to the respective Fermi energy.}
\label{fig:mngeo-fourfold}
\label{fig:ymn2-doubled-weyl}
\end{figure*}

\subsection{SSG-indicated weak topology}
SSG-indicated weak topology is well defined in the SSG framework but would be destroyed by introducing SOC. Nevertheless, as long as SOC remains sufficiently weak, remnant boundary states may persist as signatures of the underlying SSG-protected topology.
Here, we consider SSG $\mathrm{P}^{1,1,1}4^4/m^1(\mathrm{C}_4^{\mathrm{III}})$ (No.~83.1.4.1) as a representative example. Its generators are $\mathcal{C}_{4z}=\{C_{4z}^{s}||C_{4z}|\bm0\}$ and $\mathcal{M}_{z}=\{E^s||M_z|\bm0\}$. Notably, $\mathcal{M}_{z}$ reverses the spatial $z$ coordinate without acting on the spin degrees of freedom.
By coupling with compensated noncoplanar magnetism in Fig.~\ref{fig:tbcasetwo}(c), the TB Hamiltonian and symmetry matrices are
\begin{equation}
\begin{aligned}
&D(\mathcal{C}_{4z})=\tau_0\otimes e^{-i\pi\sigma_z/4},\quad
D(\mathcal{M}_{z})=\tau_z\otimes\sigma_0.\\[3pt]
&H_{\mathrm m}(\bm k)=b\tau_z\sigma_0+\delta\sin k_z\,\tau_x\sigma_0
+\tau_z\bigl[\sin k_x\,\sigma_x\\
&\quad{}+\sin k_y\,\sigma_y+(\cos k_x+\cos k_y+\lambda\cos k_z-1)\sigma_z\bigr].
\end{aligned}
\label{eq:tbcasetwo}
\end{equation}
Here, the first two terms are spin-independent, whereas the remaining terms are spin-dependent.
The SIs of this double-valued SSG are obtained as $(\mathbb Z_4)^3$,
\begin{equation}
(z^+_{4m,0},z^-_{4m,0},z^+_{4m,\pi})
=(C^+_{m,0},C^-_{m,0},C^+_{m,\pi}),
\label{eq:labile-mirror-indicators}
\end{equation}
where $C^\pm_{m,0}$ and $C^\pm_{m,\pi}$ are the Chern numbers in the mirror sectors with eigenvalues $\pm1$ on the planes $k_z=0$ and $k_z=\pi$, respectively.
In this model of Fig.~\ref{fig:tbcasetwo}(c), we computed $(z^+_{4m,0},z^-_{4m,0},z^+_{4m,\pi})=(1,3,1)$.
Explicitly, $C^+_{m,0}=C^+_{m,\pi}=+1$ and $C^-_{m,0}=C^-_{m,\pi}=-1$.
The total Chern numbers therefore vanish on both planes, $C_{k_z=0}=C_{k_z=\pi}=0$, but the nonzero mirror Chern numbers protect counter-propagating boundary branches in opposite mirror sectors on a mirror-preserving (100) surface.

Once the spin-rotation axis of $\mathcal{C}_{4z}$ is locked to its spatial rotation axis, $\mathcal{C}_{4z}$ is preserved, whereas the independent mirror $\mathcal{M}_{z}$ is broken, leaving MSG $P4$ (OG No.~75.1.661). We implement this symmetry reduction by introducing an effective interorbital SOC hopping term, yielding $H_{\mathrm{m,SOC}}(\bm k)=H_{\mathrm m}(\bm k)+\eta\tau_x(\sin k_x\,\sigma_x+\sin k_y\,\sigma_y)$. The added SOC term describes spin-dependent nearest-neighbor hopping between the two orbitals. It preserves $\mathcal{C}_{4z}$ and breaks $\mathcal{M}_{z}$, allowing the counter-propagating boundary branches of the parent model to hybridize and become gapped. The double-valued SI group of MSG $P4$ is $\mathbb Z_4$, with $z_{4C}=C_{k_z=0}=0$. Unlike the preceding example, the SOC-coupled model is topologically trivial under the remaining MSG symmetry. Thus, removing the independent mirror allows the opposite-Chern sectors to hybridize and eliminates the topological obstruction.
%This is labile SSG topology: the protecting symmetry, rather than merely the indicator detecting the topology, is lost under spin-space locking.

% \begin{figure}[t]
% \centering
% \includegraphics[width=0.5\textwidth]{figures/material_screening_statistics.pdf}
% \caption{\textbf{SSG-based screening of magnetic materials with and without SOC.}
% (a) Dataset construction by excluding incommensurate structures, fractional atomic occupancies, incorrect chemical formulas, yielding 1,822 magnetic materials. 
% (b) Classification into 1,085 collinear, 480 coplanar and 257 noncoplanar magnetic configurations based on SSGs without SOC.
% (c) Classification into 194 type-I, 845 type-III and 783 type-IV magnetic space groups (MSGs) with SOC.
% (d) SSG-based symmetry-indicator analysis without SOC.
% (d) MSG-based symmetry-indicator analysis with SOC}
% \label{fig:material-statistics}
% \end{figure}

\begin{figure*}[t]
\centering
\includegraphics[width=\textwidth]{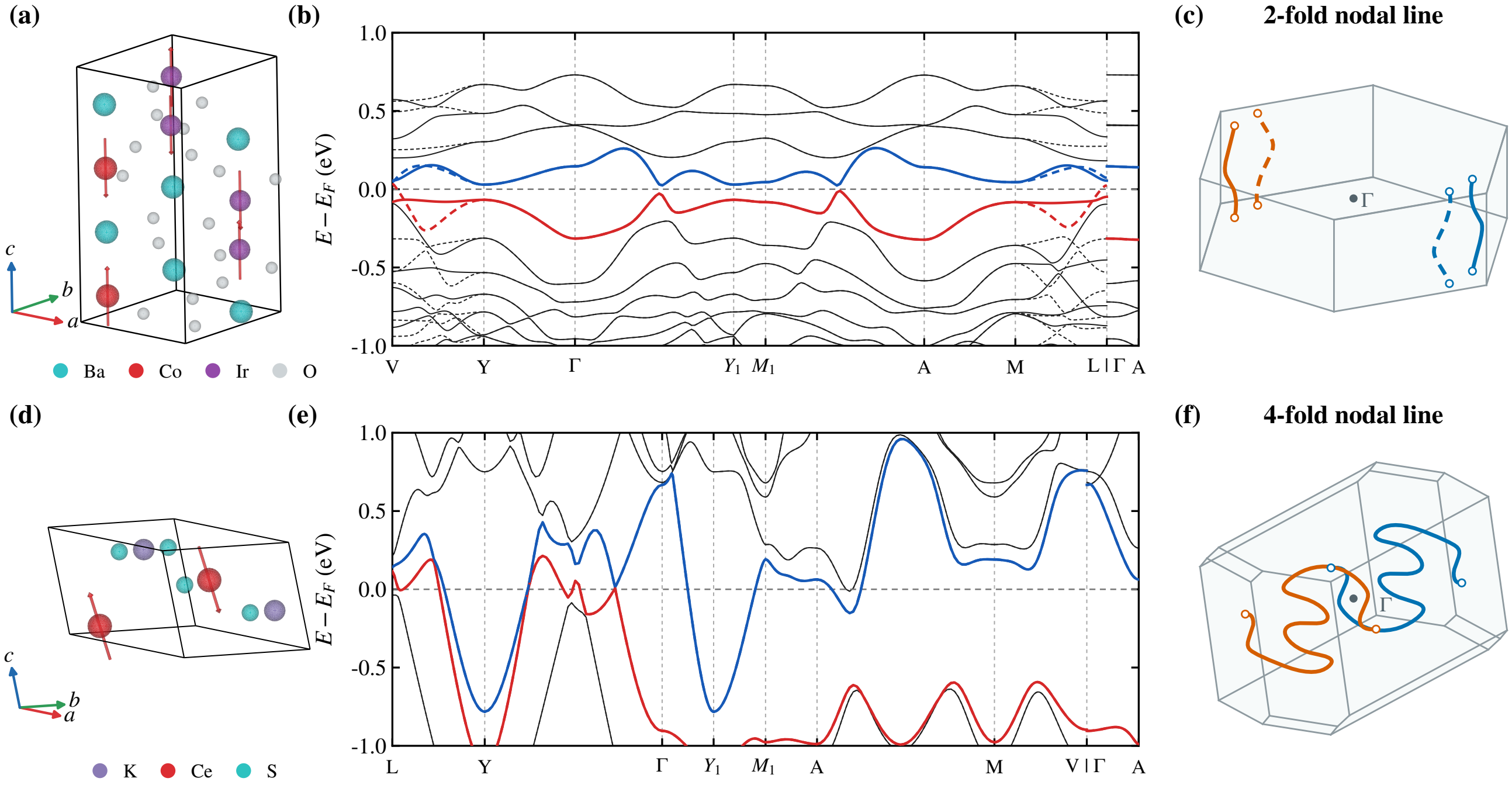}
\caption{\textbf{SSG-indicated nodal-line metals.}
(a--c) Ba$_3$CoIr$_2$O$_9$ and (d--f) KCeS$_2$, both without SOC.
(a,d) Magnetic structures; arrows indicate ordered-moment directions.
(b,e) DFT bands relative to the Fermi energy $E_F$. Red and blue highlight the nominal valence and conduction bands, respectively. Solid and dashed curves denote spin $\uparrow$ and $\downarrow$ along the conserved spin axis. $L|\Gamma$ in (b) and $V|\Gamma$ in (e) separate independent path segments.
(c,f) Nodal lines of the SSG-symmetrized Wannier models in the first Brillouin zones of the respective magnetic primitive lattices. Blue and vermilion curves distinguish the two nodal lines. The nodal lines are twofold in (c) and fourfold in (f), where the spin sectors coincide. Open circles mark pairs of equivalent points on opposite zone faces.}
\label{fig:nodal-line-si}
\end{figure*}

\section{Application to topological magnetic materials screening}
We apply our theoretical framework to the magnetic structures collected in the MAGNDATA database~\cite{Gallego2016MAGNDATA}. After excluding incommensurate structures, fractional atomic occupancies and entries with chemical compositions inconsistent with the reported formulas, we obtain a dataset of 1,822 well-defined magnetic structures.
Computational details and results are provided in Sec.~\ref{app:material-screening} of the Supplementary Materials. Our calculations show 52 FEMs, 365 ESMs, 188 ESFDs, and 21 SITMs. The classifications of all the magnetic materials are provided in Supplementary Table~\ref{tab:all-material-classification}. In the main text, we showcase some examples as follows.
% We first perform an SSG-based analysis in the absence of SOC. Based on the atomic positions and band-filling constraints imposed by SSG symmetry, we identify 52 FEMs, for which the total number of electrons is not an integer multiple of the minimal insulating band filling $\nu_{\mathrm{CR}}$. We then perform spin-polarized DFT calculations without SOC, identifying 239 ESFDs, 353 ESMs and 14 SITMs. The results are summarized in Supplementary Fig.~\ref{fig:material-statistics}(d).

%(soc的结果正文不统计了)
%We next extend the analysis to include SOC, where the relevant magnetic symmetries are described by magnetic space groups (MSGs). Applying the corresponding band-filling constraints, we identify XX FEMs. Subsequent spin-polarized DFT calculations with SOC reveal XXX ESFDs, XXX CR-violating semimetals and XX topological magnets with nonvanishing SIs. The results of this MSG-based screening are summarized in Fig.~\ref{fig:material-statistics}c.

\subsection{Symmetry-enforced semimetals}
\label{sec:mngeo-esfd}

\textbf{FEM YMn$_2$.}
The structure and magnetic configuration are shown in Fig.~\ref{fig:ymn2-doubled-weyl}(a), being a collinear AFM SSG $\mathrm{I}^{m,m,m}4_1^{m}2^{1}2^{m}(\mathrm{C}_s^{\mathrm I})$ (No.98.2.1.1.L). YMn$_2$ is a filling-enforced metal because the number of valence electrons per magnetic primitive cell, $N_e=164$, is not an integer multiple of the filling modulus $\nu_{\mathrm{CR}}=8$ for this SSG symmetry without SOC, yielding an FEM in YMn$_2$ without any calculations.
The SSG operation $\{C_{2x}^{s}||E|\boldsymbol{\tau}\}$, with $\boldsymbol{\tau}=(\tfrac12,\tfrac12,\tfrac12)$, exchanges the two spin sectors while leaving the crystal momentum invariant.
This unitary symmetry enforces equal energies and equal Berry curvatures in the two spin sectors, allowing Weyl nodes of the same chirality to coincide.

Our detailed calculations show that there is a fourfold crossing between the valence (red-colored) and conduction (blue-colored) bands at $M$ and that the dispersion is quadratic in the $k_x$--$k_y$ plane and linear along $k_z$ in Fig.~\ref{fig:ymn2-doubled-weyl}(b). Using IRSSG, we identify that the fourfold coirrep is $M_{10}^{d}(\tfrac12)$. The two identical blocks of the $k\cdot p$ Hamiltonian given in Sec.~\ref{app:material-screening} of the Supplementary Materials represent the two spin sectors. Each block describes a quadratic Weyl point with $C=+2$, giving $C_\uparrow=C_\downarrow=+2$ and total charge $C=+4$. The fourfold node at $M$ therefore consists of two same-chirality charge-two Weyl points, rather than the opposite-chirality pair of an ordinary Dirac point.
We choose the spin direction along $[201]$ in the magnetic primitive cell. Upon including SOC, the Weyl nodes do not vanish at all, but move away from $M$. As expected, the system becomes a magnetic Weyl semimetal.

\textbf{ESFD MnGeO$_3$.} In this compound, the Mn moments form a collinear AFM arrangement along the threefold axis [Fig.~\ref{fig:mngeo-fourfold}(d)], with SSG $\mathrm{R}^{1,1,1}\overline{3}^{m}(\mathrm{C}_s^{\mathrm I})$ (No.~148.1.2.1.L). All bands are doubly degenerate owing to \(PT\) symmetry. As shown in Fig.~\ref{fig:mngeo-fourfold}(e), the \(\Gamma\) point hosts a fourfold-degenerate excitation described by the coirrep \(\Gamma_{8}^{d}(\tfrac12)\). The obtained band structure shows that this fourfold degeneracy at \(\Gamma\) lies right at the Fermi level (as determined by counting the energy bands up to the total number of electrons). This result indicates that MnGeO$_3$ is an ESFD.

%Within each spin sector, $\{M_y^s|| E|\mathbf0\}$ pairs the complex-conjugate eigenvalues $e^{\pm2\pi i/3}$ of $\{E^s|| C_{3z}|\mathbf0\}$ at $\Gamma$. The antiunitary operation $\{\mathcal T|| P|\mathbf0\}$, whose square is $-1$ for spinful electrons, relates the two spin sectors and supplies the additional twofold degeneracy. These symmetries pin the fourfold crossing to $\Gamma$; away from it, the quartet separates into two doublets in the local model.

The $\mathbf k\cdot\mathbf p$ Hamiltonian and the parameters are obtained by VASP2KP~\cite{Zhang2023VASP2KP},
\begin{equation}
\begin{aligned}
H_0(\mathbf k)&=\varepsilon(\mathbf k)I_4+
\begin{pmatrix}
v_zk_z&f&0&0\\
f^*&-v_zk_z&0&0\\
0&0&-v_zk_z&f\\
0&0&f^*&v_zk_z
\end{pmatrix},\\
\varepsilon(\mathbf k)&=E_\Gamma+c_\perp(k_x^2+k_y^2)+c_zk_z^2,\\
f(\mathbf k)&=\lambda k_+^2+\mu k_zk_-,\qquad k_\pm=k_x\pm ik_y.
\end{aligned}
\label{eq:mngeo-kp-functions}
\end{equation}
The values of the parameters are listed in Supplementary Materials. The energy spectrum is given by \(E_\pm=\varepsilon\pm\sqrt{v_z^2k_z^2+|f|^2}\), with each branch doubly degenerate. The fourfold degeneracy can be understood as two coincident quadratic Weyl points of opposite chirality, related by \(PT\) symmetry. We therefore refer to this excitation as a fourfold quadratic Dirac excitation.
%The splitting is linear along the threefold axis and quadratic in the perpendicular plane. The two spin blocks describe superposed quadratic Weyl nodes of opposite chirality, related by $\{\mathcal T|| P|\mathbf0\}$. For the parameters above, their lower branches carry Chern numbers $+2$ and $-2$ on a small sphere enclosing $\Gamma$, while the upper branches carry the opposite signs. Thus the fourfold excitation without SOC is nonchiral, although each spin block has charge magnitude two.
Detailed calculations reveal two distinct types of Dirac excitations: conventional fourfold Dirac points and fourfold quadratic Dirac points. Upon including SOC, the system does not become fully gapped; instead, some Dirac points remain gapless, as detailed in Supplementary Table~\ref{tab:mngeo-dirac-nodes}.

\subsection{Symmetry indicators of nodal-line metals}
\label{sec:nodal-line-si}

%As in MSGs, many nonzero SIs in SSGs can correspond to gapless phases. In the absence of SOC, each spin sector of a collinear magnet can be treated as a spinless system. 
% In the presence of inversion symmetry $\mathcal P$ and effective time-reversal symmetry $\widetilde{\mathcal T}$, with $(\mathcal P\widetilde{\mathcal T})^2=+1$, $\mathbb Z_2$-monopole nodal lines can be diagnosed using inversion eigenvalues~\cite{Song2018PRX}.

% Let $n_-^s(\bm K)$ count inversion-odd states below the nominal valence-band cutoff in spin sector $s=\pm$ at an inversion-invariant momentum $\bm K$. We define
% \begin{equation}
% \begin{aligned}
% p_i^s&=\sum_{\bm K:\,K_i=0}n_-^s(\bm K)\pmod2,\\
% z_4^s&=\sum_{\bm K}n_-^s(\bm K)\pmod4.
% \end{aligned}
% \label{eq:nodal-sector-parities}
% \end{equation}
% Here $\bm K$ runs over inversion-invariant momenta in the original magnetic reciprocal basis. An odd $p_i^s$ enforces nodal crossings on $k_i=0$~\cite{Song2018PRX}.

\textbf{Twofold nodal lines in Ba$_3$CoIr$_2$O$_9$.}
\label{sec:nodal-baco}
The altermagnet Ba$_3$CoIr$_2$O$_9$ has SSG $\mathrm{C}^{1,1,1}2^{m}/c^{m}(\mathrm{C}_{s}^{\mathrm I})$ (No.~15.1.2.3.L), with indicator group $(\mathbb Z_2)^3\times\mathbb Z_4$. In the absence of SOC, each spin sector preserves $\mathcal P=\{E^s||P|\mathbf{0}\}$ and $\widetilde{\mathcal T}=\{M_y^s||E|\mathbf{0}\}$, where $M_y^s=\mathcal T C_{2y}^s$, with $(\mathcal P\widetilde{\mathcal T})^2=+1$. We diagnose the presence of nodal lines using inversion eigenvalues. We obtain the inversion-parity indicators $(p_1^+,p_2^+,p_3^+,z_4^+)=(0,0,1,2)$, with $p_3^+=1$ enforcing nodal crossings on the $k_3=0$ plane. The two spin sectors are related by the SSG operation $\{C_{2y}^s||C_{2y}|0,0,\tfrac12\}$, which yields $E_\uparrow(\mathbf{k})=E_\downarrow(C_{2y}\mathbf{k})$. Consequently, their nodal lines generally occupy different momenta and are twofold degenerate in Fig.~\ref{fig:nodal-line-si}(c). A closed loop linking a nodal line in each spin sector yields a nontrivial Berry phase of $\pi$.

\textbf{Fourfold nodal lines in KCeS$_2$.}
\label{sec:nodal-kces}
The $\tau T$-symmetric collinear antiferromagnet KCeS$_2$ has SSG $\mathrm{C}^{1,1,m}2^{1}/m^{1}(\mathrm{C}_{s}^{\mathrm I})$ (No.~12.2.1.1.L), with indicator group $\mathbb Z_2\times\mathbb Z_2$. In the absence of SOC, each spin sector also preserves $\mathcal P=\{E^s||P|\mathbf{0}\}$ and $\widetilde{\mathcal T}=\{M_y^s||E|\mathbf{0}\}$, with $(\mathcal P\widetilde{\mathcal T})^2=+1$. Symmetry makes the inversion-odd count even, giving
\begin{equation}
\eta^+=\frac12\sum_{\bm K}n_-^+(\bm K)\pmod2=\frac{z_4^+}{2}\pmod2.
\label{eq:nodal-kces-inversion}
\end{equation}
Here, $n_-^+(\bm K)$ counts the occupied states with odd inversion parity in the spin-up sector at the inversion-invariant momentum $\bm K$. The indicators are $(\eta^+,p_1^+)=(1,1)$,
with $p_1^+=1$ enforcing nodal crossings on the $k_1=0$ plane. In contrast to Ba$_3$CoIr$_2$O$_9$, the two spin sectors are related by the spin-translation symmetry $\mathcal E=\{C_{2y}^s||E|\tfrac12,\tfrac12,\tfrac12\}$, which yields $E_\uparrow(\mathbf{k})=E_\downarrow(\mathbf{k})$. Consequently, their nodal lines coincide in momentum space, forming fourfold-degenerate nodal lines [Fig.~\ref{fig:nodal-line-si}(f)].

\section{Conclusion and discussion}
We have established GMTQC as a comprehensive framework for understanding the symmetry and topology of electronic bands in magnetically ordered crystals. By combining little-group corepresentations, compatibility relations and elementary band corepresentations, GMTQC connects the real-space symmetry of magnetic orders to the topology of electronic band structures throughout the Brillouin zone. Going beyond conventional MSGs, this framework reveals unconventional high-fold excitations, symmetry-enforced semimetals and topological phases that can escape MSG-based symmetry indicators. Its application to the MAGNDATA database demonstrates the potential of SSG symmetry for the systematic discovery of magnetic topological materials. The complete representation-theoretic data, made freely available through the Beijing Huairou Symmetry Platform, provide a foundation for further theoretical investigations and materials predictions.

An important advantage of GMTQC is its unified treatment of magnetic electronic structures with and without SOC. In the absence of SOC, the global orientation of magnetic moments relative to the crystal lattice does not affect the SSG or the corresponding electronic band structure. In this sense, the orientation of the SSG is physically irrelevant. When SOC is included, however, spin and spatial degrees of freedom become coupled, and the remaining MSG symmetries depend on the orientation of the magnetic moments relative to the crystal lattice. As MSGs are encompassed by the SSG framework, GMTQC allows electronic band structures to be analyzed within the same formalism in both limits. This provides a systematic route to understanding how symmetry-protected band degeneracies and topological phases evolve upon introducing SOC, distinguishing those that survive from those that become gapped or split. Moreover, the independent spin and spatial symmetries captured by SSGs impose additional constraints on momentum-dependent spin textures and band crossings, offering new opportunities to investigate unconventional magnetic orders, including altermagnets and noncoplanar magnets, and their associated spin-dependent transport and topological responses.

Looking ahead, GMTQC opens new avenues for understanding and predicting unconventional quantum phenomena in magnetic materials. Recent advances in SSG-based magnetic classification and altermagnetism demonstrate how independent spin and spatial symmetries can give rise to unconventional spin splitting~\cite{Yang2025CrSb} and magnetic responses. By combining GMTQC with first-principles calculations and transport theory, one can systematically explore symmetry-protected topological phases, spin-dependent transport, and nonlinear responses governed by Berry curvature and quantum geometry. Beyond electronic bands, SSG symmetry has already revealed unconventional magnon excitations beyond the predictions of MSGs~\cite{Cort2022PRB}, suggesting further opportunities for investigating topological collective excitations in magnetic systems. Moreover, extending the symmetry analysis to superconducting order parameters~\cite{Feng2025PRB} may uncover unconventional pairing states and novel topological superconducting phases in magnetically ordered materials. Together, these developments highlight the potential of GMTQC as a unified foundation for connecting magnetic symmetry, band topology, and functional properties in quantum materials.

\textbf{Glossary of abbreviations.}
For brevity, we have introduced several abbreviations
in the text. For the readers’ convenience, we provide a glossary of the less-standard
ones here.

{\footnotesize
GMTQC (generalized magnetic topological quantum chemistry): a theoretical framework for characterizing band topology and identifying symmetry-based indicators in systems with spin space group symmetry, incorporating little-group coirreps at high-symmetry momenta, elementary band corepresentations, compatibility relations, and indicator formulas.

CR (compatibility relation): a symmetry constraint on band connectivity arising from the restriction of little-group coirreps at higher-symmetry momenta to the little groups at adjacent lower-symmetry momenta.

BR (band corepresentation): a set of bands in momentum space ($\rho_{iG}$) induced in the SSG $G$ by the representation $\rho_i$ of $G_{\bf q}$: $\rho_{iG}=\rho_i\uparrow G$. Here, $\rho_i$ denotes a coirrep of the site-symmetry group $G_{\mathbf q}$.

EBR (elementary band corepresentation): a BR that cannot be decomposed into a direct sum of any other BRs, therefore serving as the elementary building block of all general BRs.

Disconnected EBR: an EBR that can split into two or more disconnected sets of bands while preserving the SSG symmetry, with each set
satisfying the CRs. Each resulting band subset is referred to as a split EBR.

FEM (filling-enforced metal): a material whose SSG satisfies \(\nu_{\mathrm{CR}}>\nu_P\) and whose total electron count is not an integer multiple of \(\nu_{\mathrm{CR}}\), thereby enforcing metallicity solely through stoichiometric electron counting, without requiring electronic structure calculations.

ESM (enforced semimetal): a material whose occupied bands violate the compatibility relations of the corresponding SSG, thereby enforcing band crossings between the valence and conduction bands.

ESFD (enforced semimetal with Fermi degeneracy): a material in which the Fermi level, as determined by electronic band counting, cuts through a symmetry-enforced degenerate multiplet at a high-symmetry momentum.

SITM (SI-indicated topological magnet): a magnetic material whose occupied bands satisfy all CRs but exhibit nonvanishing SIs.

% SIST (SSG-indicated stable topology): the topology is invisible to MSG-based SIs but can be diagnosed
% by SSG-based SIs. 

% SIWT (SSG-indicated weak topology): the topology is well defined in the SSG framework but becomes trivial
% in the MSG classification upon including SOC. 

}

\section*{Data availability}

The data supporting the conclusions of this work are included in the article, the Supplementary Materials, and the accompanying machine-readable files. Additional information is available from the corresponding author upon reasonable request.

\bibliography{ssg_tqc_references}

@article{Zak1981,
  author = {Zak, J.},
  title = {Band representations and symmetry types of bands in solids},
  journal = {Physical Review B},
  volume = {23},
  pages = {2824--2835},
  year = {1981}
}

@article{MichelZak1999,
  author = {Michel, L. and Zak, J.},
  title = {Connectivity of energy bands in crystals},
  journal = {Physical Review B},
  volume = {59},
  pages = {5998--6001},
  year = {1999}
}

@article{Michel2001,
  author = {Michel, L. and Zak, J.},
  title = {Elementary energy bands in crystals are connected},
  journal = {Physics Reports},
  volume = {341},
  pages = {377--395},
  year = {2001}
}

@article{Brad2017N,
  author = {Bradlyn, B. and Elcoro, L. and Cano, J. and Vergniory, M. G. and Wang, Z. and Felser, C. and Aroyo, M. I. and Bernevig, B. A.},
  title = {Topological quantum chemistry},
  journal = {Nature},
  volume = {547},
  pages = {298--305},
  year = {2017},
  doi = {10.1038/nature23268}
}

@article{Cano2018,
  author = {Cano, J. and Bradlyn, B. and Wang, Z. and Elcoro, L. and Vergniory, M. G. and Felser, C. and Aroyo, M. I. and Bernevig, B. A.},
  title = {Building blocks of topological quantum chemistry: Elementary band representations},
  journal = {Physical Review B},
  volume = {97},
  pages = {035139},
  year = {2018},
  doi = {10.1103/PhysRevB.97.035139}
}

@article{Vergniory2017,
  author = {Vergniory, M. G. and Elcoro, L. and Wang, Z. and Cano, J. and Felser, C. and Aroyo, M. I. and Bernevig, B. A. and Bradlyn, B.},
  title = {Graph theory data for topological quantum chemistry},
  journal = {Physical Review E},
  volume = {96},
  pages = {023310},
  year = {2017}
}

@article{Bradlyn2018Graph,
  author = {Bradlyn, B. and Elcoro, L. and Vergniory, M. G. and Cano, J. and Wang, Z. and Felser, C. and Aroyo, M. I. and Bernevig, B. A.},
  title = {Band connectivity for topological quantum chemistry: Band structures as a graph theory problem},
  journal = {Physical Review B},
  volume = {97},
  pages = {035138},
  year = {2018}
}

@article{Cano2018Disconnected,
  author = {Cano, J. and Bradlyn, B. and Wang, Z. and Elcoro, L. and Vergniory, M. G. and Felser, C. and Aroyo, M. I. and Bernevig, B. A.},
  title = {Topology of disconnected elementary band representations},
  journal = {Physical Review Letters},
  volume = {120},
  pages = {266401},
  year = {2018}
}

@article{Bradlyn2019Fragile,
  author = {Bradlyn, B. and Wang, Z. and Cano, J. and Bernevig, B. A.},
  title = {Disconnected elementary band representations, fragile topology, and {Wilson} loops as topological indices: An example on the triangular lattice},
  journal = {Physical Review B},
  volume = {99},
  pages = {045140},
  year = {2019}
}

@article{Po2018Fragile,
  author = {Po, H. C. and Watanabe, H. and Vishwanath, A.},
  title = {Fragile topology and {Wannier} obstructions},
  journal = {Physical Review Letters},
  volume = {121},
  pages = {126402},
  year = {2018}
}

@article{Song2020Fragile,
  author = {Song, Z.-D. and Elcoro, L. and Xu, Y.-F. and Regnault, N. and Bernevig, B. A.},
  title = {Fragile Phases as Affine Monoids: Classification and Material Examples},
  journal = {Physical Review X},
  volume = {10},
  pages = {031001},
  year = {2020},
  doi = {10.1103/PhysRevX.10.031001}
}

@article{Elcoro2020Smith,
  author = {Elcoro, L. and Song, Z. and Bernevig, B. A.},
  title = {Application of induction procedure and {Smith} decomposition in calculation and topological classification of electronic band structures in the 230 space groups},
  journal = {Physical Review B},
  volume = {102},
  pages = {035110},
  year = {2020},
  doi = {10.1103/PhysRevB.102.035110}
}

@article{Khal2018PRX,
  author = {Khalaf, E. and Po, H. C. and Vishwanath, A. and Watanabe, H.},
  title = {Symmetry indicators and anomalous surface states of topological crystalline insulators},
  journal = {Physical Review X},
  volume = {8},
  pages = {031070},
  year = {2018}
}

@article{Song2018NC,
  author = {Song, Z. and Zhang, T. and Fang, Z. and Fang, C.},
  title = {Quantitative mappings between symmetry and topology in solids},
  journal = {Nature Communications},
  volume = {9},
  pages = {3530},
  year = {2018}
}

@article{Po2017NC,
  author = {Po, H. C. and Vishwanath, A. and Watanabe, H.},
  title = {Symmetry-based indicators of band topology in the 230 space groups},
  journal = {Nature Communications},
  volume = {8},
  pages = {50},
  year = {2017},
  doi = {10.1038/s41467-017-00133-2}
}

@article{Watanabe2016Filling,
  author = {Watanabe, H. and Po, H. C. and Zaletel, M. P. and Vishwanath, A.},
  title = {Filling-enforced gaplessness in band structures of the 230 space groups},
  journal = {Physical Review Letters},
  volume = {117},
  pages = {096404},
  year = {2016}
}

@article{Wata2018SA,
  author = {Watanabe, H. and Po, H. C. and Vishwanath, A.},
  title = {Structure and topology of band structures in the 1651 magnetic space groups},
  journal = {Science Advances},
  volume = {4},
  pages = {eaat8685},
  year = {2018},
  doi = {10.1126/sciadv.aat8685}
}

@article{Elco2021NC,
  author = {Elcoro, L. and Wieder, B. J. and Song, Z. and Xu, Y. and Bradlyn, B. and Bernevig, B. A.},
  title = {Magnetic topological quantum chemistry},
  journal = {Nature Communications},
  volume = {12},
  pages = {5965},
  year = {2021},
  doi = {10.1038/s41467-021-26241-8}
}

@article{Gao2022PRB,
  author = {Gao, J. and Guo, Z. and Weng, H. and Wang, Z.},
  title = {Magnetic band representations, {Fu-Kane}-like symmetry indicators, and magnetic topological materials},
  journal = {Physical Review B},
  volume = {106},
  pages = {035150},
  year = {2022}
}

@article{Tang2019N,
  author = {Tang, F. and Po, H. C. and Vishwanath, A. and Wan, X.},
  title = {Comprehensive search for topological materials using symmetry indicators},
  journal = {Nature},
  volume = {566},
  pages = {486--489},
  year = {2019}
}

@article{Zhan2019N,
  author = {Zhang, T. and Jiang, Y. and Song, Z. and Huang, H. and He, Y. and Fang, Z. and Weng, H. and Fang, C.},
  title = {Catalogue of topological electronic materials},
  journal = {Nature},
  volume = {566},
  pages = {475--479},
  year = {2019}
}

@article{Verg2019N,
  author = {Vergniory, M. G. and Elcoro, L. and Felser, C. and Regnault, N. and Bernevig, B. A. and Wang, Z.},
  title = {A complete catalogue of high-quality topological materials},
  journal = {Nature},
  volume = {566},
  pages = {480--485},
  year = {2019}
}

@article{Xu2020N,
  author = {Xu, Y. and Elcoro, L. and Song, Z. and Wieder, B. J. and Vergniory, M. G. and Regnault, N. and Chen, Y. and Felser, C. and Bernevig, B. A.},
  title = {High-throughput calculations of magnetic topological materials},
  journal = {Nature},
  volume = {586},
  pages = {702--707},
  year = {2020}
}

@article{Gallego2016MAGNDATA,
  author = {Gallego, S. V. and Perez-Mato, J. M. and Elcoro, L. and Tasci, E. S. and Hanson, R. M. and Momma, K. and Aroyo, M. I. and Madariaga, G.},
  title = {{MAGNDATA}: Towards a database of magnetic structures. {I}. {The} commensurate case},
  journal = {Journal of Applied Crystallography},
  volume = {49},
  pages = {1750--1776},
  year = {2016}
}

@article{Brin1966PRSA,
  author = {Brinkman, W. F. and Elliott, R. J.},
  title = {Theory of spin-space groups},
  journal = {Proceedings of the Royal Society of London. Series A},
  volume = {294},
  pages = {343--358},
  year = {1966}
}

@article{Litv1974P,
  author = {Litvin, D. B. and Opechowski, W.},
  title = {Spin groups},
  journal = {Physica},
  volume = {76},
  pages = {538--554},
  year = {1974}
}

@article{Liu2022PRX,
  author = {Liu, P. and Li, J. and Han, J. and Wan, X. and Liu, Q.},
  title = {Spin-group symmetry in magnetic materials with negligible spin-orbit coupling},
  journal = {Physical Review X},
  volume = {12},
  pages = {021016},
  year = {2022},
  doi = {10.1103/PhysRevX.12.021016}
}

@article{Xiao2024PRX,
  author = {Xiao, Z. and Zhao, J. and Li, Y. and Shindou, R. and Song, Z.-D.},
  title = {Spin space groups: Full classification and applications},
  journal = {Physical Review X},
  volume = {14},
  pages = {031037},
  year = {2024},
  doi = {10.1103/PhysRevX.14.031037}
}

@article{Chen2024PRX,
  author = {Chen, X. and Ren, J. and Zhu, Y. and Yu, Y. and Zhang, A. and Liu, P. and Li, J. and Liu, Y. and Li, C. and Liu, Q.},
  title = {Enumeration and representation theory of spin space groups},
  journal = {Physical Review X},
  volume = {14},
  pages = {031038},
  year = {2024},
  doi = {10.1103/PhysRevX.14.031038}
}

@article{Jian2024PRX,
  author = {Jiang, Y. and Song, Z. and Zhu, T. and Fang, Z. and Weng, H. and Liu, Z.-X. and Yang, J. and Fang, C.},
  title = {Enumeration of spin-space groups: Toward a complete description of symmetries of magnetic orders},
  journal = {Physical Review X},
  volume = {14},
  pages = {031039},
  year = {2024},
  doi = {10.1103/PhysRevX.14.031039}
}

@article{Schi2025SP,
  author = {Schiff, H. and Corticelli, A. and Guerreiro, A. and Romh{\'a}nyi, J. and McClarty, P. A.},
  title = {The crystallographic spin point groups and their representations},
  journal = {SciPost Physics},
  volume = {18},
  pages = {109},
  year = {2025}
}

@article{Song2025PRB,
  author = {Song, Z. and Yang, A. Z. and Jiang, Y. and Fang, Z. and Yang, J. and Fang, C. and Weng, H. and Liu, Z.-X.},
  title = {Constructions and applications of irreducible representations of spin-space groups},
  journal = {Physical Review B},
  volume = {111},
  pages = {134407},
  year = {2025},
  doi = {10.1103/PhysRevB.111.134407}
}

@article{Chen2025N,
  author = {Chen, X. and Liu, Y. and Liu, P. and Yu, Y. and Ren, J. and Li, J. and Zhang, A. and Liu, Q.},
  title = {Unconventional magnons in collinear magnets dictated by spin space groups},
  journal = {Nature},
  volume = {640},
  pages = {349--354},
  year = {2025},
  doi = {10.1038/s41586-025-08715-7}
}

@article{Cort2022PRB,
  author = {Corticelli, A. and Moessner, R. and McClarty, P. A.},
  title = {Spin-space groups and magnon band topology},
  journal = {Physical Review B},
  volume = {105},
  pages = {064430},
  year = {2022},
  doi = {10.1103/PhysRevB.105.064430}
}

@article{Zhang2026IRSSG,
  author = {Zhang, S. and Song, Z. and Fang, Z. and Weng, H. and Wang, Z.},
  title = {{IRSSG}: An open-source software package for spin space groups},
  journal = {Computer Physics Communications},
  volume = {326},
  pages = {110190},
  year = {2026},
  doi = {10.1016/j.cpc.2026.110190}
}

@misc{Huan2026arXiv,
  author = {Huang, Liangliang and Song, Yuanze and Wang, Houhao and Yu, Zhixian and Wan, Xiangang and Tang, Feng},
  title = {Prediction of Magnetic Topological Materials Combining Spin and Magnetic Space Groups},
  year = {2026},
  eprint = {2601.05142},
  archivePrefix = {arXiv},
  primaryClass = {cond-mat.mtrl-sci},
  doi = {10.48550/arXiv.2601.05142},
  url = {https://arxiv.org/abs/2601.05142v2}
}

@misc{hspsite,
  title = {Beijing Huairou Symmetry Platform ({HSP})},
  howpublished = {\url{https://cmpdc.iphy.ac.cn/hsp/}}
}

@article{Song2018PRX,
  author = {Song, Z. and Zhang, T. and Fang, C.},
  title = {Diagnosis for Nonmagnetic Topological Semimetals in the Absence of Spin-Orbital Coupling},
  journal = {Physical Review X},
  volume = {8},
  pages = {031069},
  year = {2018},
  doi = {10.1103/PhysRevX.8.031069}
}

@article{Liu2022FlavorWeyl,
  author = {Liu, Pengfei and Zhang, Ao and Han, Jingzhi and Liu, Qihang},
  title = {Chiral {Dirac}-like fermion in spin-orbit-free antiferromagnetic semimetals},
  journal = {The Innovation},
  volume = {3},
  number = {6},
  pages = {100343},
  year = {2022},
  doi = {10.1016/j.xinn.2022.100343}
}

@article{Zhang2023VASP2KP,
  author  = {Zhang, Sheng and Sheng, Haohao and Song, Zhi-Da and
             Liang, Chenhao and Jiang, Yi and Sun, Song and
             Wu, Quansheng and Weng, Hongming and Fang, Zhong and
             Dai, Xi and Wang, Zhijun},
  title   = {{VASP2KP}: {$k\cdot p$} Models and {Land\'{e}} {$g$}-Factors from ab initio Calculations},
  journal = {Chinese Physics Letters},
  volume  = {40},
  number  = {12},
  pages   = {127101},
  year    = {2023},
  doi     = {10.1088/0256-307X/40/12/127101}
}

@article{Kooi2019PRB,
  author = {Kooi, Sander H. and van Miert, Guido and Ortix, Carmine},
  title = {Classification of crystalline insulators without symmetry indicators: Atomic and fragile topological phases in twofold rotation symmetric systems},
  journal = {Physical Review B},
  volume = {100},
  pages = {115160},
  year = {2019},
  doi = {10.1103/PhysRevB.100.115160}
}

@article{Litvin1977,
  author  = {Litvin, D. B.},
  title   = {Spin point groups},
  journal = {Acta Crystallographica Section A},
  volume  = {33},
  number  = {2},
  pages   = {279--287},
  year    = {1977},
  doi     = {10.1107/S0567739477000709}
}

@article{Kresse1996VASP,
  author = {Kresse, G. and Furthm{\"u}ller, J.},
  title = {Efficient iterative schemes for ab initio total-energy calculations using a plane-wave basis set},
  journal = {Physical Review B},
  volume = {54},
  pages = {11169--11186},
  year = {1996},
  doi = {10.1103/PhysRevB.54.11169}
}

@article{Blochl1994PAW,
  author = {Bl{\"o}chl, P. E.},
  title = {Projector augmented-wave method},
  journal = {Physical Review B},
  volume = {50},
  pages = {17953--17979},
  year = {1994},
  doi = {10.1103/PhysRevB.50.17953}
}

@article{Perdew1996PBE,
  author = {Perdew, J. P. and Burke, K. and Ernzerhof, M.},
  title = {Generalized Gradient Approximation Made Simple},
  journal = {Physical Review Letters},
  volume = {77},
  pages = {3865--3868},
  year = {1996},
  doi = {10.1103/PhysRevLett.77.3865}
}

@article{Dudarev1998,
  author = {Dudarev, S. L. and Botton, G. A. and Savrasov, S. Y. and Humphreys, C. J. and Sutton, A. P.},
  title = {Electron-energy-loss spectra and the structural stability of nickel oxide: An {LSDA+U} study},
  journal = {Physical Review B},
  volume = {57},
  pages = {1505--1509},
  year = {1998},
  doi = {10.1103/PhysRevB.57.1505}
}

@article{Liu2026N,
  author = {Liu, Yuntian and Chen, Xiaobing and Yu, Yutong and Etxebarria, Jes{\'u}s and Perez-Mato, J. Manuel and Liu, Qihang},
  title = {Symmetry classification of magnetic orders using oriented spin space groups},
  journal = {Nature},
  volume = {652},
  pages = {869--873},
  year = {2026},
  doi = {10.1038/s41586-026-10401-1}
}

@article{Mostofi2008,
  author = {Mostofi, A. A. and Yates, J. R. and Lee, Y.-S. and Souza, I. and Vanderbilt, D. and Marzari, N.},
  title = {{wannier90}: A tool for obtaining maximally-localised {Wannier} functions},
  journal = {Computer Physics Communications},
  volume = {178},
  number = {9},
  pages = {685--699},
  year = {2008},
  doi = {10.1016/j.cpc.2007.11.016}
}

@article{Pizzi2020Wannier90,
  author = {Pizzi, G. and Vitale, V. and Arita, R. and Bl{\"u}gel, S. and Freimuth, F. and G{\'e}ranton, G. and Gibertini, M. and Gresch, D. and Johnson, C. and Koretsune, T. and Iba{\~n}ez-Azpiroz, J. and Lee, H. and Lihm, J. M. and Marchand, D. and Marrazzo, A. and Mokrousov, Y. and Mustafa, J. I. and Nohara, Y. and Nomura, Y. and Paulatto, L. and Ponc{\'e}, S. and Ponweiser, T. and Qiao, J. and Th{\"o}le, F. and Tsirkin, S. S. and Wierzbowska, M. and Marzari, N. and Vanderbilt, D. and Souza, I. and Mostofi, A. A. and Yates, J. R.},
  title = {{Wannier90} as a community code: new features and applications},
  journal = {Journal of Physics: Condensed Matter},
  volume = {32},
  number = {16},
  pages = {165902},
  year = {2020},
  doi = {10.1088/1361-648X/ab51ff}
}

@article{Smej2022PRX,
  author = {{\v{S}}mejkal, Libor and Sinova, Jairo and Jungwirth, Tomas},
  title = {Beyond Conventional Ferromagnetism and Antiferromagnetism: A Phase with Nonrelativistic Spin and Crystal Rotation Symmetry},
  journal = {Physical Review X},
  volume = {12},
  pages = {031042},
  year = {2022},
  doi = {10.1103/PhysRevX.12.031042}
}

@article{Song2026PRX,
  author = {Song, Ziyin and Qi, Ziyue and Fang, Chen and Fang, Zhong and Weng, Hongming},
  title = {Unified Symmetry Classification of Magnetic Orders via Spin Space Groups: Prediction of Coplanar Even-Wave Phases},
  journal = {Physical Review X},
  volume = {16},
  pages = {031038},
  year = {2026},
  doi = {10.1103/zy7s-j86r}
}

@article{Zak1982,
  author = {Zak, J.},
  title = {Band representations of space groups},
  journal = {Physical Review B},
  volume = {26},
  pages = {3010--3023},
  year = {1982},
  doi = {10.1103/PhysRevB.26.3010}
}

@article{Brad2016S,
  author = {Bradlyn, Barry and Cano, Jennifer and Wang, Zhijun and Vergniory, M. G. and Felser, C. and Cava, R. J. and Bernevig, B. Andrei},
  title = {Beyond {Dirac} and {Weyl} fermions: Unconventional quasiparticles in conventional crystals},
  journal = {Science},
  volume = {353},
  pages = {aaf5037},
  year = {2016},
  doi = {10.1126/science.aaf5037}
}

@article{Peng2022PRB,
  author = {Peng, Bingrui and Jiang, Yi and Fang, Zhong and Weng, Hongming and Fang, Chen},
  title = {Topological classification and diagnosis in magnetically ordered electronic materials},
  journal = {Physical Review B},
  volume = {105},
  pages = {235138},
  year = {2022},
  doi = {10.1103/PhysRevB.105.235138}
}

@article{Qi2011RMP,
  author = {Qi, X.-L. and Zhang, S.-C.},
  title = {Topological insulators and superconductors},
  journal = {Reviews of Modern Physics},
  volume = {83},
  pages = {1057--1110},
  year = {2011},
  doi = {10.1103/RevModPhys.83.1057}
}

@article{Chiu2016RMP,
  author = {Chiu, C.-K. and Teo, J. C. Y. and Schnyder, A. P. and Ryu, S.},
  title = {Classification of topological quantum matter with symmetries},
  journal = {Reviews of Modern Physics},
  volume = {88},
  pages = {035005},
  year = {2016},
  doi = {10.1103/RevModPhys.88.035005}
}

@article{Kita2009AIPCP,
  author = {Kitaev, A.},
  title = {Periodic table for topological insulators and superconductors},
  journal = {AIP Conference Proceedings},
  volume = {1134},
  pages = {22--30},
  year = {2009},
  doi = {10.1063/1.3149495}
}

@article{Ryu2010NJP,
  author = {Ryu, S. and Schnyder, A. P. and Furusaki, A. and Ludwig, A. W. W.},
  title = {Topological insulators and superconductors: Tenfold way and dimensional hierarchy},
  journal = {New Journal of Physics},
  volume = {12},
  pages = {065010},
  year = {2010},
  doi = {10.1088/1367-2630/12/6/065010}
}

@article{Fu2007PRL,
  author = {Fu, L. and Kane, C. L. and Mele, E. J.},
  title = {Topological insulators in three dimensions},
  journal = {Physical Review Letters},
  volume = {98},
  pages = {106803},
  year = {2007},
  doi = {10.1103/PhysRevLett.98.106803}
}

@book{Brad1972CP,
  author = {Bradley, C. J. and Cracknell, A. P.},
  title = {The Mathematical Theory of Symmetry in Solids: Representation Theory for Point Groups and Space Groups},
  publisher = {Clarendon Press},
  address = {Oxford},
  year = {1972}
}

@article{Krut2017PRX,
  author = {Kruthoff, J. and de Boer, J. and van Wezel, J. and Kane, C. L. and Slager, R.-J.},
  title = {Topological classification of crystalline insulators through band structure combinatorics},
  journal = {Physical Review X},
  volume = {7},
  pages = {041069},
  year = {2017},
  doi = {10.1103/PhysRevX.7.041069}
}

@article{Ono2018PRB,
  author = {Ono, S. and Watanabe, H.},
  title = {Unified understanding of symmetry indicators for all internal symmetry classes},
  journal = {Physical Review B},
  volume = {98},
  pages = {115150},
  year = {2018},
  doi = {10.1103/PhysRevB.98.115150}
}

@article{Corn2021PRR,
  author = {Cornfeld, E. and Carmeli, S.},
  title = {Tenfold topology of crystals: Unified classification of crystalline topological insulators and superconductors},
  journal = {Physical Review Research},
  volume = {3},
  pages = {013052},
  year = {2021},
  doi = {10.1103/PhysRevResearch.3.013052}
}

@article{Liu2025NP,
  author = {Liu, Qihang and Dai, Xi and Bl{\"u}gel, Stefan},
  title = {Different facets of unconventional magnetism},
  journal = {Nature Physics},
  volume = {21},
  pages = {329--331},
  year = {2025},
  doi = {10.1038/s41567-024-02750-3}
}

@article{Chen2026N,
  author = {Cheng, Erjian and Yang, Yixing and Gao, Yifan and Priessnitz, Jan and Hao, Yiqing and Liu, Jieyi and Lou, Rui and Fedorov, Alexander and Yao, Mengyu and Prots, Yuri and Chen, Houke and Koban, Ralf and Shi, Xuemin and Chan, Ying-Ting and Burkhardt, Ulrich and Goodge, Berit H. and Schnelle, Walter and Hasse, Vicky and Ansari, Jaafar and Lu, Zhuocheng and Bencok, Peter and van der Laan, Gerrit and Hashimoto, Makoto and Lu, Donghui and Osiecki, Jacek and Liu, Zhanfeng and Cui, Shengtao and S{\'a}nchez-Barriga, Jaime and Rader, Oliver and Chen, Yulin and Wang, Hua and Zang, Jiadong and Noohinejad, Leila and Wu, Weida and {\v{S}}mejkal, Libor and Liu, Junwei and Liu, Zhongkai and Felser, Claudia},
  title = {Evidence for {$p$}-wave magnetism in electronic band structure of metallic {EuSi}},
  journal = {Nature},
  volume = {659},
  pages = {947--954},
  year = {2026},
  doi = {10.1038/s41586-026-11295-9}
}

@article{Jung2025N,
  author = {Jungwirth, Tom{\'a}{\v s} and Fernandes, Rafael M. and Fradkin, Eduardo and MacDonald, Allan H. and Sinova, Jairo and {\v S}mejkal, Libor},
  title = {Altermagnetism: An unconventional spin-ordered phase of matter},
  journal = {Newton},
  volume = {1},
  pages = {100162},
  year = {2025},
  doi = {10.1016/j.newton.2025.100162}
}

@article{Hell2023arXiv,
  author = {Hellenes, Anna Birk and Jungwirth, Tom{\'a}{\v s} and Jaeschke-Ubiergo, Rodrigo and Chakraborty, Atasi and Sinova, Jairo and {\v S}mejkal, Libor},
  title = {{P}-wave magnets},
  journal = {arXiv preprint arXiv:2309.01607},
  year = {2023},
  doi = {10.48550/arXiv.2309.01607}
}

@misc{Song2026arXiv,
  author = {Song, Ziyin and Fang, Zhong and Fang, Chen and Weng, Hongming},
  title = {Crystal symmetry predicts unconventional magnetism},
  year = {2026},
  eprint = {2609.29989},
  archivePrefix = {arXiv},
  primaryClass = {cond-mat.mtrl-sci},
  doi = {10.48550/arXiv.2609.29989},
  url = {https://arxiv.org/abs/2609.29989}
}

@misc{Zhou2026arXiv,
  author = {Zhou, Hanjing and Mu, Yuxuan and Zhang, Dingwen and Li, Yuhui and Chen, Xiaobing and Chu, Hangbing and Jiang, Fan and Kan, Erjun and Duan, Chun-Gang and Wang, Di and Liu, Huimei and Liu, Qihang and Gong, Xin-Gao and Wan, Xiangang},
  title = {Magnetic Structures Database from Symmetry-aided High-Throughput Calculations},
  year = {2026},
  eprint = {2601.01617},
  archivePrefix = {arXiv},
  primaryClass = {cond-mat.mtrl-sci},
  doi = {10.48550/arXiv.2601.01617},
  url = {https://arxiv.org/abs/2601.01617}
}

@article{Li2026PRX,
  author = {Li, Yuhui and Zeng, Sike and Yu, Yutong and Xiong, Renzheng and Zhao, Yu-Jun and Chen, Xiaobing and Liu, Qihang},
  title = {Symmetry-Guided Prediction of Magnetic-Ordered Ground States},
  journal = {Physical Review X},
  volume = {16},
  pages = {041053},
  year = {2026},
  doi = {10.1103/8ftb-swx9}
}

@article{Nomo2026PRX,
  author = {Nomoto, Takuya and Shinohara, Kohei and Watanabe, Hikaru and Arita, Ryotaro},
  title = {Systematic Magnetic Structure Generation Based on Oriented Spin Space Groups: Formulation, Applications, and High-Throughput First-Principles Calculations},
  journal = {Physical Review X},
  volume = {16},
  pages = {041052},
  year = {2026},
  doi = {10.1103/8n3w-h2t1}
}

@article{Yang2025CrSb,
  author = {Yang, G. and Li, Z. and Yang, S. and Li, J. and Zheng, H. and Zhu, W. and Pan, Z. and Xu, Y. and Cao, S. and Zhao, W. and Jana, A. and Zhang, J. and Ye, M. and Song, Y. and Hu, L.-H. and Yang, L. and Fujii, J. and Vobornik, I. and Shi, M. and Yuan, H. and Zhang, Y. and Xu, Y. and Liu, Y.},
  title = {Three-dimensional mapping of the altermagnetic spin splitting in {CrSb}},
  journal = {Nature Communications},
  volume = {16},
  pages = {1442},
  year = {2025},
  doi = {10.1038/s41467-025-56647-7}
}

@article{Feng2025PRB,
  author = {Feng, X. and Zhang, Z.},
  title = {Superconducting order parameters in spin space groups: Methodology and application},
  journal = {Physical Review B},
  volume = {111},
  pages = {054520},
  year = {2025},
  doi = {10.1103/PhysRevB.111.054520}
}

@article{Song2020Science,
  author  = {Song, Zhi-Da and Elcoro, Luis and
             Bernevig, B. Andrei},
  title   = {Twisted bulk-boundary correspondence
             of fragile topology},
  journal = {Science},
  volume  = {367},
  number  = {6479},
  pages   = {794--797},
  year    = {2020},
  doi     = {10.1126/science.aaz7650}
}

% \input{appendices/appendix_index}
% \input{appendices/appendix_full}
% Two-page preview. The full table files remain the only source of data.
% Truncated tables end with a single rule and "To be continued".
% Row limits are calibrated for this manuscript's REVTeX layout.
% If the font, table headers, or row heights change, check pagination again.
% EBR tables: stop at the second explicit page boundary.
\ExplSyntaxOn
\ior_new:N \l__ssg_preview_file_ior
\tl_new:N \l__ssg_preview_source_tl
\int_new:N \l__ssg_preview_rows_int
\cs_new_protected:Npn \SSGPreviewTable #1#2
  {
    \group_begin:
    \int_compare:nNnTF {#2} = {0}
      {
        % S8 and S9 use a separate REVTeX ruledtabular on each page.
        \cs_set:Npn \__ssg_preview_ebr_footer: {Continued~on~next~page}
        \cs_set:Npn \SSGPreviewLastEBRPage
          { \cs_set:Npn \__ssg_preview_ebr_footer: {To~be~continued} }
        \cs_set:cpn {array@row@pst@float}
          {
            \noalign{\vskip\doublerulesep}\hline
            \multicolumn{13}{r@{}}{\__ssg_preview_ebr_footer:}\cr
          }
      }
      {
        % Replace the final double rule only for the truncated longtables.
        \cs_set_eq:NN \__ssg_preview_endfoot: \endfoot
        \cs_set:Npn \endfoot ##1 \endlastfoot
          {
            \str_if_eq:nnT {#1} {material_classification_table}
              { \multicolumn{6}{r@{}}{Continued~on~next~page}\\ }
            \__ssg_preview_endfoot:
            \hline
            \multicolumn{\int_use:c {LT@cols}}{r}{To~be~continued}\\
            \endlastfoot
          }
      }
    \ior_open:Nn \l__ssg_preview_file_ior {appendices/#1.tex}
    \int_set:Nn \l__ssg_preview_rows_int {-1}
    \tl_build_begin:N \l__ssg_preview_source_tl
    \ior_str_map_inline:Nn \l__ssg_preview_file_ior
      {
        \int_compare:nNnTF {#2} = {0}
          {
            \str_if_eq:eeT {##1} {\token_to_str:N \newpage}
              {
                \int_incr:N \l__ssg_preview_rows_int
                \int_compare:nNnT {\l__ssg_preview_rows_int} = {1}
                  { \ior_map_break: }
                \tl_build_put_right:Nn \l__ssg_preview_source_tl
                  { \SSGPreviewLastEBRPage }
              }
          }
          {
            \str_if_eq:eeT {##1} {\token_to_str:N \end \c_left_brace_str longtable \c_right_brace_str}
              { \ior_map_break: }
            \str_if_eq:eeT {##1} {\token_to_str:N \endlastfoot}
              { \int_zero:N \l__ssg_preview_rows_int }
            \int_compare:nNnT {\l__ssg_preview_rows_int} > {-1}
              {
                \str_if_in:nnT {##1} {&} { \int_incr:N \l__ssg_preview_rows_int }
              }
          }
        \tl_build_put_right:Nn \l__ssg_preview_source_tl {##1^^J}
        \int_compare:nNnT {#2} > {0}
          { \int_compare:nNnT {\l__ssg_preview_rows_int} = {#2}
              { \ior_map_break: } }
      }
    \ior_close:N \l__ssg_preview_file_ior
    \tl_build_end:N \l__ssg_preview_source_tl
    \int_compare:nNnTF {#2} = {0}
      { \tl_put_right:Nn \l__ssg_preview_source_tl { \clearpage \endgroup } }
      { \tl_put_right:Nn \l__ssg_preview_source_tl { \end{longtable} \endgroup } }
    \exp_after:wN \tex_scantokens:D \exp_after:wN { \l__ssg_preview_source_tl }
    \group_end:
  }
\ExplSyntaxOff
\let\AppendixIndexMode\undefined
\appendix
\setcounter{table}{0}
\renewcommand{\thetable}{S\arabic{table}}
\renewcommand{\theHtable}{supp.\arabic{table}}
\clearpage
\setcounter{figure}{0}
\renewcommand{\thefigure}{S\arabic{figure}}
\renewcommand{\theHfigure}{supp.\arabic{figure}}
\onecolumngrid
\section*{Supplementary Materials}
\begingroup
\color{black}
\hypersetup{linkcolor=black}
\normalsize
\setlength{\parskip}{0pt}
\setcounter{tocdepth}{1}
\makeatletter
\renewcommand{\@pnumwidth}{3em}
\renewcommand{\@tocrmarg}{4em}
\renewcommand{\@dotsep}{2.5}
\newcommand{\AppendixContentsEntry}[2]{%
  \@dottedtocline{1}{0pt}{2.8em}%
    {\hyperref[#1]{\numberline{\ref*{#1}.}#2}}%
    {\hyperref[#1]{\pageref*{#1}}}%
  \vspace{3pt}%
}
\makeatother

\subsection*{Contents}
\AppendixContentsEntry{app:symmetries-and-methods}{Detailed derivations and procedures of GMTQC}
\AppendixContentsEntry{app:high-degeneracy-kp}{Analytical $k\cdot p$ Hamiltonians for high-degeneracy excitations}
\AppendixContentsEntry{app:doubled-weyl-model}{Doubled Weyl points in $\tau\mathcal T$ collinear AFM SSGs}
\AppendixContentsEntry{app:material-screening}{Application to the search for topological magnetic materials}

\subsection*{List of Tables}
\AppendixContentsEntry{longtab-H1}{The corresponding SSGs for 1,421 MSGs}
\AppendixContentsEntry{tab:collinear-double-indicators}{Symmetry-based indicators of electronic band topology for collinear SSGs (double-valued)}
\AppendixContentsEntry{tab:coplanar-double-indicators}{Symmetry-based indicators of electronic band topology for coplanar SSGs (double-valued)}
\AppendixContentsEntry{tab:noncoplanar-double-indicators}{Symmetry-based indicators of electronic band topology for noncoplanar SSGs (double-valued)}
\AppendixContentsEntry{tab:collinear-single-indicators}{Symmetry-based indicators of magnon band topology for collinear SSGs (single-valued)}
\AppendixContentsEntry{tab:coplanar-single-indicators}{Symmetry-based indicators of magnon band topology for coplanar SSGs (single-valued)}
\AppendixContentsEntry{tab:noncoplanar-single-indicators}{Symmetry-based indicators of magnon band topology for noncoplanar SSGs (single-valued)}
\AppendixContentsEntry{tab:disconnected-ebr-double}{The list of disconnected EBRs (double-valued)}
\AppendixContentsEntry{tab:disconnected-ebr-single}{The list of disconnected EBRs (single-valued)}
\AppendixContentsEntry{tab:results-single-indicator-distribution}{All kinds of SI groups for magnon band structures in the single-valued SSGs}
\AppendixContentsEntry{tab:characterization-collinear-double}{Characterization of the 1,421 collinear SSGs (double-valued)}
\AppendixContentsEntry{tab:characterization-collinear-single}{Characterization of the 1,421 collinear SSGs (single-valued)}
\AppendixContentsEntry{tab:characterization-coplanar-double}{Characterization of the 24,788 coplanar SSGs (double-valued)}
\AppendixContentsEntry{tab:characterization-coplanar-single}{Characterization of the 24,788 coplanar SSGs (single-valued)}
\AppendixContentsEntry{tab:characterization-noncoplanar-double}{Characterization of the 157,289 noncoplanar SSGs (double-valued)}
\AppendixContentsEntry{tab:characterization-noncoplanar-single}{Characterization of the 157,289 noncoplanar SSGs (single-valued)}
\AppendixContentsEntry{tab:material-kp-parameters}{The $k\cdot p$ models for MnGeO$_3$ and YMn$_2$ without SOC}
\AppendixContentsEntry{tab:mngeo-dirac-nodes}{Dirac nodes in MnGeO$_3$ without and with SOC}
\AppendixContentsEntry{tab:all-material-classification}{The computational results of magnetic materials from MAGNDATA}
\par
\endgroup
\clearpage
\twocolumngrid
\makeatletter
\@booleantrue\raggedcolumn@sw
\makeatother
\begingroup
\linespread{0.95}\selectfont
\setlength{\abovedisplayskip}{4pt plus 1pt minus 1pt}
\setlength{\belowdisplayskip}{4pt plus 1pt minus 1pt}
\setlength{\belowdisplayshortskip}{4pt plus 1pt minus 1pt}
\section{Detailed derivations and procedures of GMTQC}
\label{app:symmetries-and-methods}
%\subsection{Momentum \texorpdfstring{$k$}{k}-Stars and Little-Group Coirreps}
We begin by briefly reviewing the fundamental concepts of SSGs. An SSG operation $O_\alpha=\{U_\alpha|| R_\alpha|\boldsymbol\tau_\alpha\}$ acts on spin through $U_\alpha$ and on position through $\{R_\alpha|\boldsymbol\tau_\alpha\}$. 
%Here $U_\alpha$ is an orthogonal matrix in spin coordinates, while $R_\alpha$ and $\boldsymbol\tau_\alpha$ are the spatial point transformation and translation. 
Unlike in an MSG, the spin operation $U_\alpha$  is not fixed by the spatial operation $R_\alpha$. %The pairs $(U_\alpha,R_\alpha)$ form the spin point group obtained by suppressing translations. 
{Proper spin rotations ($ \det U_\alpha=1$) act unitarily on electronic states, whereas improper spin rotations ($  \det U_\alpha =-1$), including time reversal, act antiunitarily. }%For a proper spin rotation $U_\alpha$, let $Q_\alpha$ denote its SU(2) matrix acting on the electronic spinor. In fractional reciprocal coordinates, 
In momentum space, the $k$-little group is defined as
\begin{equation}
\LG{\bm k}=\{O_\alpha\in\SSG\mid (\det U_\alpha)R_\alpha\bm k=\bm k+\bm G\},
\label{eq:methods-k-action-little-group}
\end{equation}
where $\bm G$ is a reciprocal lattice vector.
The SSG numerical character tables of the $k$-little groups are obtained in Ref.~\cite{Song2025PRB}. In addition, the coirreps of electronic Bloch states at all $k$-points in magnetically ordered systems can be computed by IRSSG directly from the density functional theory (DFT) wavefunctions~\cite{Zhang2026IRSSG}.

\subsection{Coirreps at $k$ points}
In this work, we have derived the complete set of maximal high-symmetry $k$ points (HSKPs) and a corresponding minimal set of $k$-paths for each SSG, which are available on the HSP website~\cite{hspsite}.
First, we define the maximal HSKPs as those momenta \(\mathbf{k}\) whose little groups contain the little groups of all adjacent momenta \(\mathbf{k}'\) in reciprocal space, 
\[
LG(\mathbf{k}')\subseteq LG(\mathbf{k}), \qquad \forall ~\mathbf{k}'\text{ adjacent to }\mathbf{k}.
\]
In this sense, the maximal HSKPs represent symmetry-maximal momenta in the Brillouin zone and naturally serve as the vertices of a graph-theoretical construction of symmetry-representative $k$-paths.
We then formulate the connectivity among the maximal HSKPs as a graph, with the maximal HSKPs serving as vertices and the symmetry-inequivalent high-symmetry $k$-line segments connecting them as edges. Using graph-theoretical algorithms, we identify a minimal set of $k$-paths that connects all maximal HSKPs while eliminating symmetry-equivalent and redundant segments. The resulting minimal set of $k$-paths provides a compact yet symmetry-complete representation of the high-symmetry structure of the Brillouin zone, enabling a systematic analysis of band connectivity and CRs.

\subsection{Compatibility Relations}
Following the symmetry-based ($k$-coirreps) description, in order to characterize a set of bands separated from the others, we have to obtain the CRs at all maximal HSKPs through the minimal set of $k$-paths. %These wave vectors may belong to points, lines, or planes. 
At each representative $\bm k_i~(\bm p_s)$ chosen above, let $\rho_\alpha^{\bm k_i}~(\xi_\beta^{\bm p_s})$ denote a coirrep $\alpha~(\beta)$ and let $n_\alpha^{\bm k_i}~(n_\beta^{\bm p_s})$ count its occurrences in the selected bands. The set of nonnegative multiplicities $\{n_\alpha^{\bm k_i}\}$ defines a band vector. % in a fixed coirrep order. Its components remain unchanged under continuous deformations that preserve the symmetry and the separating gaps.
{Three key conditions must be satisfied.
First, the dimension-weighted sum $\sum_\alpha\dim(\rho_\alpha^{\bm k_i})n_\alpha^{\bm k_i}$ gives the same total band number at every $\bm k_i$.
Second, let ${\vb*p_s}$ be a nonmaximal $k$-manifold connecting
maximal $\bm k_i$ and  $\bm k_j$. Restricting $\rho_\alpha^{\bm k_i}$ to $\LG{\bm p_s}$ gives $m_{\beta\alpha}^{i{\vb*p_s}}$ copies of $\xi_\beta^{\bm p_s}$; define $m_{\beta\gamma}^{j{\vb*p_s}}$ analogously at $\bm k_j$. Bands arriving from the two endpoints must have matching path representations. Thus, for every $\beta$,
\[
\sum_\alpha m_{\beta\alpha}^{i{\vb*p_s}}n_\alpha^{\bm k_i}
=\sum_\gamma m_{\beta\gamma}^{j{\vb*p_s}}n_\gamma^{\bm k_j}.
\]
These CRs constrain which endpoint multiplets can connect without involving additional bands.~\cite{Brad2017N,Vergniory2017,Bradlyn2018Graph,Elco2021NC}
Third, \emph{antiunitary} operations in an SSG can pair representations at the same or symmetry-related wave vectors. The local pairing is incorporated in the coirreps, while symmetry-related wave vectors must carry the corresponding multiplicities. Brillouin-zone periodicity imposes further identifications when reciprocal-lattice translations permute the coirrep labels.~\cite{MichelZak1999}
}

We include these three types of relations to obtain compatible integer band vectors, which form an Abelian group (labeled as $\{\rm CR\}$). 
For a connecting manifold $\bm p_s$ adjacent to $\bm k_i$, restriction
to $\LG{\bm p_s}$ gives
$n_\beta^{\bm p_s}=\sum_\alpha m_{\beta\alpha}^{i\bm p_s}n_\alpha^{\bm k_i}$.
Let $\widetilde{\bm n}$ collect the multiplicities on the maximal HSKPs
and the connecting manifolds, and let $P$ select the maximal-HSKP
components. Combining the three sets of constraints into an integer
matrix $C_{\mathrm{full}}$ gives
\[
C_{\mathrm{full}}\widetilde{\bm n}=0,\qquad
\{\mathrm{CR}\}=P\ker_{\mathbb Z} C_{\mathrm{full}}.
\]
In a Smith decomposition $L C_{\mathrm{full}}R=D_C$, the columns of
$R$ corresponding to zero columns of $D_C$ form an integer basis $K$
of the kernel. The nonzero columns of the column Hermite normal form
of $PK$ then give a basis of $\{\mathrm{CR}\}$.
If $d_{\mathrm{CR}}$ is the number of independent integer generators and $\bm b_i$ are these generators, every element has the unique expansion
\begin{equation}
\bm n=\sum_{i=1}^{d_{\mathrm{CR}}}m_i\bm b_i,
\qquad m_i\in\mathbb Z.
\label{eq:results-cr-generators}
\end{equation}
The coefficients $m_i$ are the coordinates of $\bm n$ in the chosen integer basis; a \emph{physical} band set requires the components $n_i$ to be nonnegative.
{In this work, we have derived the CRs for all SSGs and obtained the basis $\{\bm b_i\}$ and its dimension $d_{\mathrm{CR}}$, which are presented on the Beijing HSP website.}
%This construction organizes the solutions of the symmetry constraints without specifying local orbitals. Identifying which of these solutions arise from localized states requires the real-space band representations considered next.

% The nonnegative solutions specify symmetry-allowed band multiplicities; they do not exclude crossings at generic momenta that are invisible to these symmetry labels.~\cite{Wata2018SA}
% A physical band structure
% is described by a nonnegative band vector satisfying all
% compatibility relations. For stable comparison, formal
% integer differences of such vectors are allowed, producing
% the free Abelian group {CR}.

%\input{table/table-double-linear-si.tex}
%\input{table/table-single-linear-si.tex}

\subsection{Band Corepresentations}

%The compatibility relations describe which momentum-space band multiplicities can occur, but they do not determine whether those bands can be represented by localized orbitals. 
The complementary real-space object is a BR, which describes a set of bands that can be continuously deformed, without closing the relevant energy gap or breaking the symmetry~\cite{Brad2017N,Po2017NC,Wata2018SA,Elco2021NC}, to an atomic limit of localized orbitals with vanishing intersite hopping. Equivalently, the SSG BRs are obtained by inducing symmetry-allowed representations of the site-symmetry groups associated with Wyckoff positions to the full SSG. An EBR $\bm e_j$ is a BR that cannot be decomposed into a direct sum of other BRs and therefore serves as an elementary building block from which all general BRs can be constructed.~\cite{Michel2001}

Let $\bm q$ represent a Wyckoff orbit of $\mathcal G=\SSG$ and
$\mathcal G_{\bm q}$ denote its site-symmetry group. For a site coirrep
$\rho$, the induced BR and its decomposition at $\bm k_i$ are
\[
\begin{aligned}
\mathcal B_{\bm q,\rho}
&=\operatorname{Ind}_{\mathcal G_{\bm q}}^{\mathcal G}\rho,\\
\mathcal B_{\bm q,\rho}(\bm k_i)
&\simeq\bigoplus_\alpha
a_\alpha^{\bm k_i}(\bm q,\rho)\rho_\alpha^{\bm k_i}.
\end{aligned}
\]
Character decomposition gives the multiplicities $a_\alpha^{\bm k_i}(\bm q,\rho)$.
Arranged in the same order as the components of $\bm n$, they form
the BR vector.

In order to get EBRs for SSGs, we have derived the character tables for all SPGs in this work (released online~\cite{hspsite}).
Based on the Fourier transformation, we systematically derive the complete set of BRs for all SSGs and obtain a total of 1,751,284 (2,384,115) EBRs for double-valued (single-valued) SSGs. Specifically, for the double-valued case, we identify 22,474, 252,584, and 1,476,226 EBRs for collinear, coplanar, and noncoplanar SSGs, respectively.
Based on the real-space construction, the Abelian group $\{\rm BR\}$ is expressed as follows:
\begin{equation}
\{\mathrm{BR}\}=
\left\{\sum_{j=1}^{n_{\mathrm{EBR}}}t_j\bm e_j
\;\middle|\;t_j\in\mathbb Z\right\},
\label{eq:results-br-generators}
\end{equation}
where $n_{\mathrm{EBR}}$ is the total number of EBRs for the given SSG.

Since $t_j$ must be nonnegative for a physical BR, some fragile topological phases correspond to the zero element of the SI group and are therefore not detected by SIs, even though they do not correspond to an atomic limit~\cite{Po2018Fragile,Song2020Fragile,Bradlyn2019Fragile}.

BRs induced from nonmaximal Wyckoff positions (WPs) are necessarily decomposable, and EBRs are therefore induced from maximal WPs. However, not all BRs induced from maximal WPs  are elementary, as some can still be decomposed into smaller BRs.

\subsection{Symmetry-Based Indicators of magnetic topology}
A more detailed symmetry-based classification should be derived in the SSG framework.
The momentum-space and real-space constructions use the same basis of $k$-coirreps. 
Two compatible band structures that differ by an EBR have the same stable symmetry content: after adding localized bands to either side, one can pass from one to the other without changing the representation obstruction. The resulting SI is therefore
\begin{equation}
\ZSSG=\frac{\{\mathrm{CR}\}}{\{\mathrm{BR}\}}.
\label{eq:results-topological-quotient}
\end{equation}
Every BR represents the zero element of this quotient. A nonzero element means that the compatible representation content cannot be reduced to localized Wannier functions by adding or removing BRs. For a globally gapped set of occupied bands, it gives a symmetry-detectable obstruction to a symmetric localized description. 
For an isolated set of bands satisfying the CRs, a nonvanishing SI rules out a symmetric, localized Wannier description, whereas a vanishing SI does not exclude topology beyond the SI classification~\cite{Po2017NC,Kooi2019PRB}.

To evaluate the quotient, let $B=(\bm b_1,\ldots,\bm b_{d_{\mathrm{CR}}})$
and collect the EBR vectors as columns of $E$. Since every EBR satisfies
the CRs, $E=BM$ for an integer matrix $M$. For every SSG, we find
$d=\operatorname{rank}M=d_{\mathrm{BR}}=d_{\mathrm{CR}}$.
The Smith decomposition~\cite{Elcoro2020Smith} gives
\[
UMV=(D\;\;0),\qquad D=\operatorname{diag}(s_1,\ldots,s_d),
\]
where $U$ and $V$ are unimodular integer matrices and the positive
integers $s_i$ satisfy $s_i\mid s_{i+1}$. For a compatible band vector
$\bm n=B\bm m$, the SI group and the corresponding indicators are
\[
\ZSSG\simeq\bigoplus_{i:\,s_i>1}\mathbb Z_{s_i},
\qquad z_i=(U\bm m)_i\bmod s_i.
\]
Adding a BR changes $(U\bm m)_i$ by a multiple of $s_i$ and thus leaves
$z_i$ unchanged.

%On the other hand, if the bands are isolated only on the high-symmetry manifolds, the same nonzero representation obstruction can instead indicate that crossings are unavoidable away from those manifolds.~\cite{Wata2018SA,Elco2021NC} such as inversion and $S_4$ symmetry only.

{
The SIs are summarized in
Table~\ref{tab:results-order-classes}.
Detailed information on the SI-nontrivial SSGs is provided in
Tables~\ref{tab:collinear-double-indicators},
\ref{tab:coplanar-double-indicators},
\ref{tab:noncoplanar-double-indicators},
\ref{tab:collinear-single-indicators},
\ref{tab:coplanar-single-indicators},
and~\ref{tab:noncoplanar-single-indicators},
while the symmetry and filling data for all 183,498 SSGs are summarized in
Tables~\ref{tab:characterization-collinear-double},
\ref{tab:characterization-collinear-single},
\ref{tab:characterization-coplanar-double},
\ref{tab:characterization-coplanar-single},
\ref{tab:characterization-noncoplanar-double},
and~\ref{tab:characterization-noncoplanar-single}.
The complete SI classifications for the double- and single-valued
cases are listed in
Table~\ref{tab:results-double-indicator-distribution}
and Supplementary Table~\ref{tab:results-single-indicator-distribution}, respectively.
}

\section{Analytical $k\cdot p$ Hamiltonians for high-degeneracy excitations}
\label{app:high-degeneracy-kp}

\ifdefined\AppendixIndexMode
We give the linearized Hamiltonians and little-group generator representations
for the three representative excitations discussed in the main text.

% Reserve the equation numbers from high_degeneracy_kp.tex without printing formulas.
\subsection{Twelvefold degeneracy in collinear SSGs}
\refstepcounter{equation}\label{eq:class3-standard-full}
\refstepcounter{equation}\label{eq:class3-generators}
\addtocounter{equation}{2}

\subsection{Sixteenfold degeneracy in coplanar SSGs}
\refstepcounter{equation}\label{eq:class5-standard-full}
\refstepcounter{equation}\label{eq:class5-dirac-spectrum}
\refstepcounter{equation}\label{eq:class5-generators}

\subsection{Sixteenfold degeneracy in noncoplanar SSGs}
\refstepcounter{equation}\label{eq:class7-full}
\refstepcounter{equation}\label{eq:class7-coupling}
\refstepcounter{equation}\label{eq:class7-generators}
\addtocounter{equation}{1}
\else
We give the linearized Hamiltonians and little-group generator representations for the three representative excitations discussed in the main text. Crossing momenta $\mathbf k_0$ are given in fractional reciprocal coordinates, whereas $\mathbf k$ denotes the Cartesian momentum measured from each crossing. We retain terms up to linear order, choose the crossing energy as zero, and use the real nonzero parameter $v$ as the overall linear-dispersion scale. We write $k_\pm=k_x\pm ik_y$. All generator representations below are evaluated at $\mathbf k_0$ and use the same basis as the corresponding Hamiltonian. The symbols $\sigma_i,\tau_i,\mu_i,\nu_i,\rho_i$ denote Pauli matrices, with subscript $0$ denoting $I_2$; $\mathcal K$ denotes complex conjugation.
\subsection{Twelvefold degeneracy in collinear SSGs}
Among the SSGs listed in Table~\ref{tab:maximal-degeneracies}, we consider the double-valued corepresentation $R_{11}^{d}(\tfrac12)$ of SSG $\mathrm{I}^{m,m,m}m^{m}\overline{3}^{m}m^{m}(C_s^{\mathrm I})$ (No.~229.2.1.2.L) at $\mathbf k_0=(1/2,1/2,1/2)$. Using Cartesian spin-1 matrices, we write
\begin{equation}\begin{gathered}
H_{12}(\mathbf k)=v\begin{pmatrix}T&\alpha V_1&0&0\\\alpha V_1&-T&0&0\\0&0&T&\alpha V_1\\0&0&\alpha V_1&-T\end{pmatrix},\\[4pt]
T(\mathbf k)=\mathbf k\cdot\mathbf S_1=\begin{pmatrix}0&ik_x&-ik_y\\-ik_x&0&ik_z\\ik_y&-ik_z&0\end{pmatrix},\\[4pt]
V_1(\mathbf k)=\begin{pmatrix}0&-k_x&-k_y\\-k_x&0&-k_z\\-k_y&-k_z&0\end{pmatrix}.
\end{gathered}\label{eq:class3-standard-full}\end{equation}
The real dimensionless coupling $\alpha$ hybridizes the opposite-chirality spin-1 Weyl blocks. At $\alpha=0$, the Hamiltonian consists of four spin-1 Weyl blocks, two of each chirality. The spectrum is $E=0,\pm|v||\mathbf k|$, with each energy branch fourfold degenerate away from $\mathbf k=0$.
Along the Cartesian axes, the spectrum is $E=0,\pm v(1+\alpha)|\mathbf k|,\pm v(1-\alpha)|\mathbf k|$. For $\alpha>0$ and $\alpha\ne1$, the five branches, ordered from lowest to highest energy, have degeneracies $2,2,4,2,2$. At $\alpha=1$, the inner dispersive branches merge with the central branch, producing an eightfold zero-energy degeneracy along these axes for $\mathbf k\ne0$. For $\alpha>1$, the coefficient $1-\alpha$ changes sign, reversing the signed slopes of the inner branches.
The generator representations are
\begin{equation}\begin{aligned}
D\!\left(\{C_{2z}^{s}|| C_{3,[111]}^{+}|\mathbf0\}\right)&=i\sigma_z\otimes\tau_0\otimes C_3,\\[4pt]
D\!\left(\{C_{2y}^{s}|| C_{2z}|(\tfrac12,\tfrac12,-\tfrac12)\}\right)&=\sigma_x\otimes\tau_0\otimes C_z,\\[4pt]
D\!\left(\{M_x^{s}|| E|\mathbf0\}\right)&=(\sigma_z\otimes\tau_z\otimes I_3)\mathcal K,\\[4pt]
D\!\left(\{E^{s}|| C_{2,[110]}|\mathbf0\}\right)&=-\sigma_z\otimes\tau_z\otimes C_{110},\\[4pt]
D\!\left(\{E^{s}|| P|(\tfrac12,\tfrac12,\tfrac12)\}\right)&=-\sigma_z\otimes\tau_y\otimes I_3,
\end{aligned}\label{eq:class3-generators}\end{equation}
\begin{equation}\begin{gathered}
C_3=\begin{pmatrix}0&1&0\\0&0&1\\1&0&0\end{pmatrix},C_z=\begin{pmatrix}1&0&0\\0&-1&0\\0&0&-1\end{pmatrix},\\[4pt]
C_{110}=\begin{pmatrix}-1&0&0\\0&0&1\\0&1&0\end{pmatrix}.
\end{gathered}\end{equation}
The continuous spin rotation about the ordered-moment axis is represented by
\begin{equation}D\!\left(\{C_{\theta z}^{s}|| E|\mathbf0\}\right)=e^{i\theta\sigma_z/2}\otimes\tau_0\otimes I_3.\end{equation}
\subsection{Sixteenfold degeneracy in coplanar SSGs}
For the double-valued corepresentation $A_2^{d}$ of SSG $\mathrm{I}^{m,m,m}4^{m}/m^{2}c^{m}m^{1}(C_{4v}^{\mathrm{II}})$ (No.~140.4.2.10.P) at $\mathbf k_0=(1/2,1/2,0)$, the linearized Hamiltonian and its constituent blocks are
\begin{equation}\begin{gathered}
H_{16}^{\mathrm{gen}}(\mathbf k)=v\begin{pmatrix}D_{1/2}&0&0&0\\0&-D_{1/2}&0&0\\0&0&D_{1/2}&0\\0&0&0&-D_{1/2}\end{pmatrix},\\ D_{1/2}(\mathbf k)=\begin{pmatrix}W(\mathbf k)&\alpha V_2(\mathbf k)\\\alpha V_2^\dagger(\mathbf k)&-W(\mathbf k)\end{pmatrix},\\[6pt]
W(\mathbf k)=\mathbf k\cdot\mathbf S_{\frac12}=\frac12\begin{pmatrix}k_z&wk_-\\wk_+&-k_z\end{pmatrix} \\
V_2(\mathbf k)=\begin{pmatrix}-k_z&-\gamma k_+\\\gamma k_-&k_z\end{pmatrix}.
\end{gathered}\label{eq:class5-standard-full}\end{equation}

The real dimensionless parameter $w$ specifies the relative in-plane slope, while $\alpha$ controls the overall hybridization and $\gamma$ its relative in-plane component. The notation $\mathbf k\cdot\mathbf S_{1/2}$ includes the velocity anisotropy displayed explicitly above; at $w=1$, $S_{1/2,i}$ are the standard spin-$1/2$ matrices.
For $\alpha=0$ and $w\ne0$, the coupling $\alpha V_2$ vanishes and $D_{1/2}=W\oplus(-W)$ is a massless Dirac Hamiltonian in the chiral basis. The full model therefore consists of four Dirac copies, with spectrum
\begin{equation}E_\pm(\mathbf k)=\pm\frac{|v|}{2}\sqrt{w^2(k_x^2+k_y^2)+k_z^2}.\label{eq:class5-dirac-spectrum}\end{equation}
Each branch is eightfold degenerate away from $\mathbf k=0$. For $v>0$, the band Chern numbers of $vW$ and $-vW$, ordered from lowest to highest energy within each decoupled Weyl block, are $(+1,-1)$ and $(-1,+1)$, respectively.
The generator representations are
\begin{equation}\begin{aligned}
&D\!\left(\{C_{2,[110]}^{s}|| C_{4z}^{+}|\mathbf0\}\right)\\
&\qquad=e^{-i\pi\sigma_z/4}\otimes\tau_y\otimes\mu_y\otimes e^{-i\pi\nu_z/4},\\[4pt]
&D\!\left(\{C_{2x}^{s}|| E|(0,0,\tfrac12)\}\right)\\
&\qquad=i\sigma_y\otimes\tau_0\otimes\mu_0\otimes\nu_0,\\[4pt]
&D\!\left(\{M_z^{s}|| E|\mathbf0\}\right)\\
&\qquad=e^{-i\pi/4}(\sigma_x\otimes\tau_x\otimes\mu_y\otimes\nu_y)\mathcal K,\\[4pt]
&D\!\left(\{E^{s}|| C_{2,[110]}|(\tfrac12,0,\tfrac12)\}\right)\\
&\qquad=-\frac{i}{\sqrt2}\sigma_x\otimes\tau_0\otimes\mu_0\otimes(\nu_x+\nu_y),\\[4pt]
&D\!\left(\{E^{s}|| P|(\tfrac12,\tfrac12,\tfrac12)\}\right)\\
&\qquad=\sigma_0\otimes\tau_x\otimes\mu_0\otimes\nu_0.
\end{aligned}\label{eq:class5-generators}\end{equation}
\subsection{Sixteenfold degeneracy in noncoplanar SSGs}
As a representative example, we consider the double-valued corepresentation $R_6^{d}$ of SSG $\mathrm{P}^{m,m,m}m^{1}\overline{3}^{3}m^{2}(O_h^{\mathrm{III}})$ (No.~221.8.6.2) at $\mathbf k_0=(1/2,1/2,1/2)$. Using standard spin-$3/2$ matrices, we write a one-parameter linearized Hamiltonian as
\begin{equation}\begin{gathered}H_{16}^{3/2}(\mathbf k)=v\begin{pmatrix}Q&\alpha V_3&0&0\\\alpha V_3&-Q&0&0\\0&0&Q&\alpha V_3\\0&0&\alpha V_3&-Q\end{pmatrix},\\
Q(\mathbf k)=\mathbf k\cdot\mathbf S_{\frac32}=\frac12\begin{pmatrix}3k_z&\sqrt3\,k_-&0&0\\\sqrt3\,k_+&k_z&2k_-&0\\0&2k_+&-k_z&\sqrt3\,k_-\\0&0&\sqrt3\,k_+&-3k_z\end{pmatrix}\\
V_3(\mathbf k)=\begin{pmatrix}k_z&0&0&k_+\\0&-k_z&k_-&0\\0&k_+&k_z&0\\k_-&0&0&-k_z\end{pmatrix}.\label{eq:class7-coupling}\end{gathered}\end{equation}
The real dimensionless parameter $\alpha$ controls the coupling between opposite-chirality spin-$3/2$ Weyl blocks. For $\alpha=0$, the Hamiltonian reduces to four spin-$3/2$ Weyl blocks, two of each chirality. The spectrum consists of the four branches $E=\pm\frac{|v|}{2}|\mathbf k|$ and $E=\pm\frac{3|v|}{2}|\mathbf k|$, each fourfold degenerate away from $\mathbf k=0$.
The generator representations are
\begin{equation}\begin{aligned}
&D\!\left(\{C_{3,[111]}^{s,-}|| P C_{3,[111]}^{+}|(0,\tfrac12,\tfrac12)\}\right)\\
&\qquad=\frac{\rho_0+i(\rho_x+\rho_y+\rho_z)}2\otimes\tau_y\otimes R_3,\\[6pt]
&D\!\left(\{C_{2,[101]}^{s}|| C_{4y}^{+}|(\tfrac12,0,\tfrac12)\}\right)\\
&\qquad=-\frac{\rho_z+i\rho_0}{\sqrt2}\otimes\tau_0\otimes R_{4y},\\[6pt]
&D\!\left(\{M_{[011]}^{s}|| C_{2,[110]}|(\tfrac12,\tfrac12,\tfrac12)\}\right)\\
&\qquad=\left[\frac{1-i}{2}(\rho_x+\rho_z)\otimes\tau_0\otimes R_{4z}^{-1}\right]\mathcal K,
\end{aligned}\label{eq:class7-generators}\end{equation}
\begin{equation}\begin{gathered}
R_3=e^{-\frac{2\pi i}{3\sqrt3}(S_{3/2,x}+S_{3/2,y}+S_{3/2,z})},\\[4pt]
R_{4y}=e^{-i\pi S_{3/2,y}/2},\qquad R_{4z}^{-1}=e^{i\pi S_{3/2,z}/2}.
\end{gathered}\end{equation}
\fi

\section{Doubled Weyl points in $\tau\mathcal T$ collinear AFM SSGs}
\label{app:doubled-weyl-model}
\ifdefined\AppendixIndexMode
We give a four-band model for SSG-indicated doubled Weyl points and their
splitting under weak SOC.
\nocite{Song2018PRX,Liu2022FlavorWeyl}

% Preserve the full-version equation and figure numbers without displaying them.
\refstepcounter{equation}\label{eq:doubled-weyl-si}
\refstepcounter{equation}\label{eq:doubled-weyl-model}
\addtocounter{equation}{1}
\refstepcounter{equation}\label{eq:doubled-weyl-soc}
\refstepcounter{figure}\label{fig:doubled-weyl-model}
\else

For the collinear SSG
$\mathrm{P}^{1,1,m}2^{1}(\mathrm{C}_{s}^{\mathrm I})$
(No.~3.2.1.1.L), the symmetry-indicator group is
$X^{\mathrm{SSG}}=\mathbb Z_2$.
Within either conserved spin sector, the antiunitary symmetry
$\mathcal A=\mathcal T C_{2y}^{s}$ satisfies $\mathcal A^2=+1$,
and the indicator can be expressed as~\cite{Song2018PRX}
\begin{equation}
\nu=\sum_{k_x,k_z\in\{0,\pi\}}
n_{-,\uparrow}(k_x,0,k_z)\pmod 2,
\label{eq:doubled-weyl-si}
\end{equation}
where $n_{-,\uparrow}$ counts occupied spin-up states with
$C_{2y}$ eigenvalue $-1$.
For bands satisfying the compatibility relations, $\nu=1$ generically enforces Weyl crossings away from high-symmetry lines.
The unitary spin-space operation
$G=\{C_{2y}^{s}|| E|0,0,\tfrac12\}$
exchanges the two spin sectors at the same momentum and imposes
$C_{\downarrow}=C_{\uparrow}$.
Consequently, a simple Weyl node in either sector is doubled into a fourfold linear crossing with total charge $C=\pm2$, rather than a charge-neutral Dirac point~\cite{Liu2022FlavorWeyl}.

\begin{figure}[!htbp]
\centering
\includegraphics[width=0.4\textwidth]{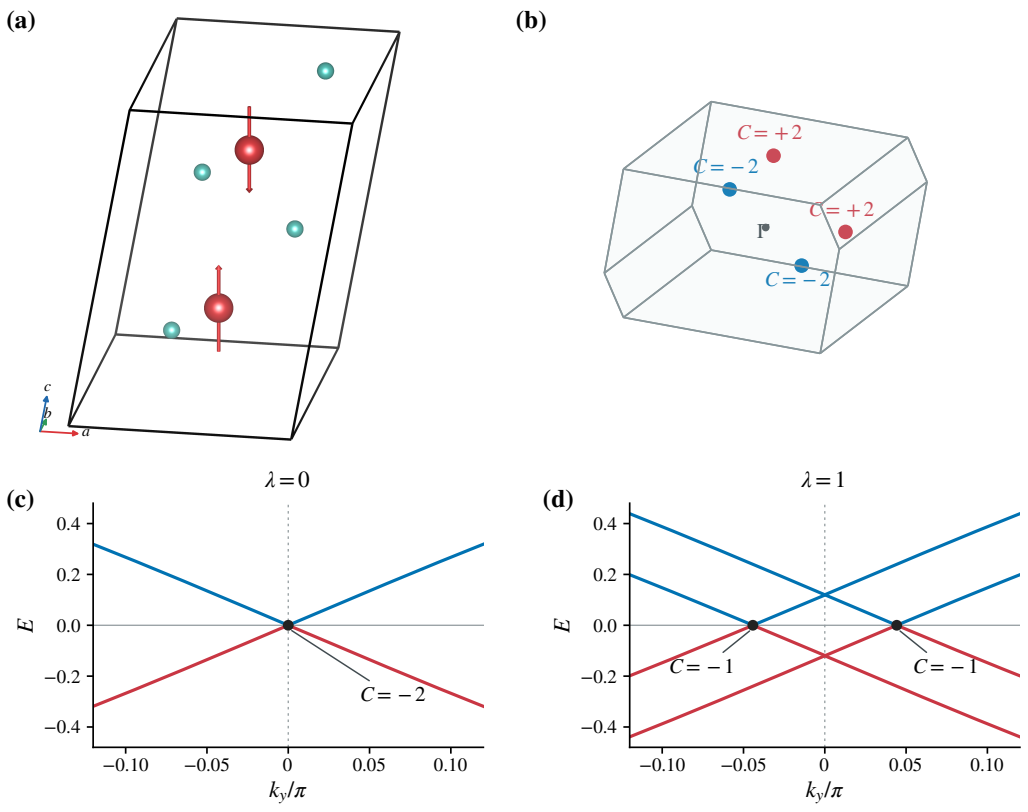}
\caption{\textbf{SSG-indicated doubled Weyl points and their splitting under weak SOC.}
(a) Model magnetic structure. Red spheres denote the magnetic sites, with arrows indicating their antiparallel moments, and cyan spheres denote nonmagnetic background sites that remove inversion symmetry and are excluded from the four-band basis.
(b) Four doubled Weyl nodes in the first Brillouin zone at $m=1/2$ and $\lambda=0$; blue and red markers carry $C=-2$ and $C=+2$, respectively. Boundary-equivalent nodes are shown only once.
(c,d) Band dispersions along $k_x=\pi/3$, $k_z=-\pi/3$, varying $k_y$, for $\lambda=0$ and $1$, respectively, using Eq.~\eqref{eq:doubled-weyl-soc} with $v=0.12$. Red and blue curves represent the lower and upper pairs of bands. Each curve in (c) is twofold degenerate. The fourfold $C=-2$ node in (c) splits into two twofold $C=-1$ nodes in (d).}
\label{fig:doubled-weyl-model}
\end{figure}

An explicit four-band realization in the basis
$(A\uparrow,B\uparrow,A\downarrow,B\downarrow)$ is
\begin{equation}
H(\mathbf k)=
\begin{pmatrix}
M&f_+&0&0\\
f_+^*&-M&0&0\\
0&0&-M&f_-\\
0&0&f_-^*&M
\end{pmatrix},
\label{eq:doubled-weyl-model}
\end{equation}
where $k_i=\mathbf k\cdot\mathbf a_i$ and
\begin{equation}
\begin{aligned}
M(\mathbf k)&=m-\cos k_x,\\
f_\pm(\mathbf k)&=\frac12\bigl[e^{-ik_x}+e^{i(k_x-k_z)}\\
&\qquad\mp i(1+e^{-ik_z})\sin k_y\bigr].
\end{aligned}
\end{equation}
Energies are measured in units of the hopping amplitude.
At half filling and $m=1/2$, the model has $\nu=1$ and four doubled Weyl nodes:
$(\pm\pi/3,0,\mp\pi/3)$ with $C=-2$ and
$(\pm\pi/3,\pi,\mp\pi/3)$ with $C=+2$.

Their nonzero total charge prevents weak SOC from fully gapping the enclosed crossings as long as the direct gap on a surrounding closed surface remains open.
The fourfold degeneracy itself need not survive: a doubled Weyl node can split into two same-chirality Weyl nodes while retaining the enclosed charge $C=\pm2$~\cite{Liu2022FlavorWeyl}.
We illustrate this behavior with the symmetry-allowed spin-mixing term
\begin{equation}
H_\lambda(\mathbf k)=H(\mathbf k)+v\lambda\,s_x\otimes\tau_z,
\label{eq:doubled-weyl-soc}
\end{equation}
where $s_i$ and $\tau_i$ are Pauli matrices acting on spin and sublattice, respectively.
We set $v=0.12$, with $\lambda=0$ and $1$ denoting the absence and presence of SOC.
At $\lambda=1$, each fourfold node splits into two twofold Weyl nodes of the same chirality, as shown in Fig.~\ref{fig:doubled-weyl-model}.
\fi

\begin{figure*}[!t]
\linespread{1}\selectfont
\input{appendices/material_screening_figure}
\end{figure*}
\section{Application to the search for topological magnetic materials}
\label{app:material-screening}

\textbf{First-principles calculations.}
Spin-polarized density-functional theory calculations were performed
using the Vienna Ab initio Simulation Package (VASP)~\cite{Kresse1996VASP}.
The electron--ion interactions were treated using the
projector-augmented-wave (PAW) method~\cite{Blochl1994PAW}, and the exchange-correlation
functional was described within the generalized gradient approximation
of Perdew--Burke--Ernzerhof~\cite{Perdew1996PBE}.
Calculations were performed both without and with SOC, using the
corresponding magnetic configurations.
For each material, the plane-wave kinetic-energy cutoff was set
to at least 1.3 times the largest recommended cutoff among the
constituent PAW potentials.
The Brillouin zone was sampled using $\Gamma$-centered $k$-point
meshes with a nominal reciprocal-space resolution of
$2\pi\times0.03~\text{\AA}^{-1}$ for the self-consistent calculations.
For the localized orbitals of the magnetic atoms, the Hubbard
parameter~\cite{Dudarev1998} was set to $U=3$~eV for $d$ orbitals and $U=7$~eV
for $f$ orbitals.
Wannier-based tight-binding Hamiltonians were constructed using
Wannier90~\cite{Mostofi2008,Pizzi2020Wannier90}.

\textbf{Screening and classification.}
Fig.~\ref{fig:material-statistics}(a) summarizes the workflow for applying our framework to magnetically ordered materials. Starting from the magnetic structure and the primitive-cell electron count $N_e$, IRSSG identifies the SSG and determines the coirreps of the Bloch states obtained from VASP calculations. We first check whether the filling satisfies $N_e/\nu_{\mathrm{CR}}\in\mathbb{Z}$. If this condition is satisfied, we then check whether the occupied states form complete coirreps and satisfy the CRs. Failure of the first check indicates filling-enforced metallicity, whereas failure of either of the other two checks indicates symmetry-enforced semimetallicity. For band sets passing these checks, a nonzero SI diagnoses symmetry-indicated stable topology. When the SI vanishes, EBR decomposition distinguishes fragile topology from atomic-limit-compatible symmetry data. The real-space orbital centers are further compared with the atomic positions to distinguish conventional and obstructed atomic limits.

We first perform an SSG-based analysis in the absence of SOC. Based on the atomic positions and band-filling constraints imposed by SSG symmetry, we identify 52 FEMs, for which the total number of electrons is not an integer multiple of the filling modulus $\nu_{\mathrm{CR}}$. We then perform spin-polarized DFT calculations without SOC, identifying 188 ESFDs, 365 ESMs and 21 SITMs. The results are summarized in Supplementary Fig.~\ref{fig:material-statistics}(d).

%(soc的结果正文不统计了)
We next extend the analysis to include SOC, where the relevant magnetic symmetries are described by magnetic space groups (MSGs). Applying the corresponding band-filling constraints, we identify 38 FEMs. Subsequent spin-polarized DFT calculations with SOC reveal 5 ESFDs, 245 CR-violating semimetals and 120 topological magnets with nonvanishing SIs. The results of this MSG-based screening are summarized in Fig.~\ref{fig:material-statistics}(f).

For YMn$_2$ without SOC, the $k\cdot p$ model at $M$ is
\begin{equation}
\begin{aligned}
H_M(\mathbf{k}) &= \operatorname{diag}[Q(\mathbf{k}),Q(\mathbf{k})],\\
Q(\mathbf{k}) &= \bigl[E_M+c_\perp(k_x^2+k_y^2)+c_zk_z^2\bigr]I_2\\
&\quad +v_zk_z\sigma_z+\lambda_1(k_x^2-k_y^2)\sigma_x\\
&\quad +2\lambda_2k_xk_y\sigma_y.
\end{aligned}
\end{equation}
Table~\ref{tab:material-kp-parameters} lists the parameters of the $k\cdot p$ models for MnGeO$_3$ [Eq.~\eqref{eq:mngeo-kp-functions}] and YMn$_2$ without SOC.
The positions, dispersion types, and spin-resolved Chern numbers of the Dirac nodes in MnGeO$_3$ without and with SOC are summarized in Table~\ref{tab:mngeo-dirac-nodes}.
The symmetry groups and material-resolved classifications without and with SOC are listed in Table~\ref{tab:all-material-classification}.

\par\endgroup
\onecolumngrid
\clearpage

\begingroup
\color{black}
\SSGPreviewTable{longtab-ssg2msg}{97}
\clearpage
\begin{table*}[!t]
\begin{ruledtabular}
	\caption{Symmetry-based indicators of electronic band topology for the 1,421 collinear SSGs (double-valued). Only the 404 SSGs with nontrivial SI groups are listed, grouped by SI group. The columns give the SI group, the number of SSGs with that SI group, and the corresponding SSG serial numbers. The corresponding single-valued results are tabulated in Supplementary Table~\ref{tab:collinear-single-indicators}.}
\begin{tabular}{ccp{0.78\textwidth}}%\hline\hline
 SI & Number & \shortstack{SSG\\serial number} \\ 
%\cline{3-4}
\hline
$\mathbb{Z}_2$ & 241 &
3.2.1.1.L,
3.2.1.2.L,
5.2.1.2.L,
10.1.2.2.L,
10.2.1.4.L,
11.2.1.1.L,
11.2.1.2.L,
12.2.1.5.L,
12.2.1.6.L,
13.1.2.2.L,
13.2.1.2.L,
14.2.1.1.L,
15.2.1.2.L,
16.1.2.1.L,
17.1.2.2.L,
18.1.2.2.L,
21.1.2.2.L,
25.1.2.2.L,
25.2.1.3.L,
27.1.2.2.L,
27.2.1.1.L,
27.2.1.3.L,
28.1.2.3.L,
30.1.2.3.L,
32.1.2.2.L,
34.1.2.2.L,
35.1.2.2.L,
35.2.1.3.L,
37.1.2.2.L,
37.2.1.1.L,
39.2.1.3.L,
42.2.1.7.L,
45.2.1.1.L,
47.2.1.3.L,
48.2.1.1.L,
49.1.2.2.L,
49.2.1.1.L,
49.2.1.2.L,
49.2.1.3.L,
49.2.1.4.L,
49.2.1.5.L,
49.2.1.6.L,
50.2.1.1.L,
50.2.1.2.L,
50.2.1.3.L,
51.1.2.6.L,
51.2.1.3.L,
51.2.1.7.L,
52.1.2.5.L,
53.1.2.5.L,
53.2.1.1.L,
53.2.1.2.L,
53.2.1.3.L,
53.2.1.4.L,
54.1.2.3.L,
54.1.2.5.L,
54.2.1.1.L,
54.2.1.2.L,
54.2.1.3.L,
54.2.1.4.L,
55.1.2.4.L,
55.2.1.3.L,
56.1.2.2.L,
56.1.2.4.L,
57.1.2.5.L,
57.1.2.7.L,
57.2.1.3.L,
58.1.2.4.L,
59.1.2.5.L,
59.2.1.3.L,
60.1.2.5.L,
60.1.2.6.L,
61.1.2.3.L,
62.1.2.5.L,
62.1.2.6.L,
62.1.2.7.L,
63.1.2.7.L,
63.2.1.5.L,
63.2.1.6.L,
63.2.1.7.L,
64.1.2.6.L,
64.2.1.1.L,
64.2.1.2.L,
64.2.1.5.L,
64.2.1.7.L,
65.2.1.3.L,
65.2.1.10.L,
65.2.1.11.L,
66.1.2.2.L,
66.2.1.1.L,
66.2.1.2.L,
66.2.1.3.L,
66.2.1.4.L,
66.2.1.5.L,
66.2.1.6.L,
67.2.1.3.L,
67.2.1.7.L,
67.2.1.8.L,
68.1.2.2.L,
68.2.1.1.L,
68.2.1.2.L,
68.2.1.3.L,
68.2.1.4.L,
69.2.1.3.L,
69.2.1.6.L,
71.2.1.2.L,
71.2.1.4.L,
72.2.1.1.L,
72.2.1.4.L,
72.2.1.5.L,
72.2.1.6.L,
73.2.1.1.L,
74.2.1.2.L,
74.2.1.3.L,
75.1.2.1.L,
75.2.1.1.L,
75.2.1.2.L,
75.2.1.4.L,
77.1.2.1.L,
77.2.1.4.L,
79.2.1.1.L,
79.2.1.2.L,
81.1.2.1.L,
81.2.1.2.L,
83.1.2.2.L,
83.2.1.5.L,
84.1.2.2.L,
84.2.1.2.L,
85.1.2.2.L,
85.2.1.1.L,
85.2.1.2.L,
86.1.2.2.L,
86.2.1.1.L,
87.1.2.1.L,
87.2.1.3.L,
87.2.1.4.L,
88.1.2.1.L,
89.1.2.1.L,
90.1.2.1.L,
93.1.2.1.L,
94.1.2.1.L,
99.1.2.1.L,
99.2.1.3.L,
100.1.2.1.L,
101.1.2.1.L,
101.1.2.3.L,
102.1.2.1.L,
103.1.2.1.L,
103.1.2.2.L,
103.1.2.3.L,
103.2.1.1.L,
104.1.2.1.L,
104.1.2.2.L,
105.1.2.1.L,
105.1.2.2.L,
106.1.2.1.L,
106.1.2.2.L,
108.2.1.1.L,
112.1.2.2.L,
114.1.2.2.L,
116.1.2.2.L,
119.1.2.1.L,
120.1.2.1.L,
121.1.2.1.L,
122.1.2.1.L,
123.2.1.3.L,
124.1.2.3.L,
124.1.2.6.L,
124.1.2.7.L,
124.2.1.1.L,
124.2.1.2.L,
124.2.1.4.L,
125.1.2.5.L,
125.1.2.7.L,
126.1.2.5.L,
126.1.2.6.L,
126.1.2.7.L,
127.2.1.3.L,
128.1.2.6.L,
128.1.2.7.L,
129.1.2.5.L,
129.2.1.3.L,
130.1.2.3.L,
130.1.2.5.L,
130.1.2.6.L,
130.1.2.7.L,
131.1.2.6.L,
132.1.2.7.L,
133.1.2.5.L,
133.1.2.6.L,
133.1.2.7.L,
134.1.2.5.L,
134.1.2.7.L,
135.1.2.6.L,
136.1.2.7.L,
137.1.2.5.L,
137.1.2.6.L,
138.1.2.5.L,
138.1.2.7.L,
139.2.1.3.L,
140.2.1.1.L,
140.2.1.7.L,
141.1.2.5.L,
141.1.2.7.L,
142.1.2.5.L,
142.1.2.7.L,
162.2.1.1.L,
162.2.1.2.L,
164.2.1.1.L,
164.2.1.2.L,
166.2.1.1.L,
166.2.1.2.L,
168.2.1.1.L,
171.2.1.1.L,
172.2.1.1.L,
175.1.2.2.L,
175.2.1.2.L,
177.1.2.1.L,
180.1.2.1.L,
181.1.2.1.L,
183.1.2.1.L,
183.2.1.4.L,
184.1.2.1.L,
191.1.2.6.L,
191.1.2.7.L,
191.2.1.3.L,
192.1.2.3.L,
192.1.2.6.L,
192.1.2.7.L,
193.1.2.5.L,
193.1.2.6.L,
193.1.2.7.L,
194.1.2.5.L,
194.1.2.6.L,
194.1.2.7.L,
201.2.1.1.L,
204.2.1.2.L,
222.1.2.3.L,
224.1.2.3.L,
227.1.2.3.L,
228.1.2.3.L \\
$\mathbb{Z}_2\times \mathbb{Z}_2$ & 111 &
3.1.1.1.L,
10.2.1.2.L,
10.2.1.5.L,
11.1.1.1.L,
12.2.1.1.L,
12.2.1.2.L,
12.2.1.4.L,
13.2.1.1.L,
13.2.1.3.L,
13.2.1.4.L,
14.1.1.1.L,
15.2.1.1.L,
27.1.1.1.L,
37.1.1.1.L,
48.1.1.1.L,
48.1.2.3.L,
49.1.1.1.L,
49.1.2.4.L,
50.1.1.1.L,
50.1.2.4.L,
50.1.2.5.L,
51.1.2.5.L,
52.1.1.1.L,
52.1.2.6.L,
52.1.2.7.L,
53.1.1.1.L,
53.1.2.6.L,
54.1.1.1.L,
54.1.2.6.L,
54.1.2.7.L,
56.1.1.1.L,
56.1.2.5.L,
57.1.2.6.L,
58.1.1.1.L,
59.1.2.4.L,
60.1.1.1.L,
60.1.2.7.L,
63.1.2.5.L,
63.1.2.6.L,
64.1.2.5.L,
64.1.2.7.L,
65.1.2.4.L,
66.1.1.1.L,
66.1.2.4.L,
67.1.2.4.L,
67.1.2.5.L,
68.1.1.1.L,
68.1.2.4.L,
68.1.2.5.L,
69.1.2.3.L,
70.1.1.1.L,
70.1.2.3.L,
71.1.2.3.L,
72.1.2.4.L,
72.1.2.5.L,
73.1.2.3.L,
74.1.2.4.L,
74.1.2.5.L,
75.1.1.1.L,
77.1.1.1.L,
81.2.1.1.L,
81.2.1.3.L,
82.1.1.1.L,
82.2.1.1.L,
83.1.2.1.L,
83.2.1.2.L,
83.2.1.3.L,
84.1.2.1.L,
84.2.1.1.L,
85.1.1.1.L,
85.1.2.1.L,
85.1.2.3.L,
86.1.1.1.L,
86.1.2.1.L,
86.1.2.3.L,
87.1.2.3.L,
87.2.1.2.L,
88.1.1.1.L,
88.1.2.3.L,
103.1.1.1.L,
111.1.2.1.L,
112.1.2.1.L,
113.1.2.1.L,
114.1.2.1.L,
115.1.2.1.L,
116.1.2.1.L,
117.1.2.1.L,
118.1.2.1.L,
124.1.1.1.L,
128.1.1.1.L,
130.1.1.1.L,
131.1.2.5.L,
132.1.2.5.L,
135.1.2.5.L,
136.1.2.5.L,
139.1.2.5.L,
140.1.2.5.L,
162.1.1.1.L,
163.1.1.1.L,
164.1.1.1.L,
165.1.1.1.L,
166.1.1.1.L,
167.1.1.1.L,
168.1.1.1.L,
171.1.1.1.L,
172.1.1.1.L,
176.1.1.1.L,
184.1.1.1.L,
192.1.1.1.L,
201.1.1.1.L,
203.1.1.1.L \\
$\mathbb{Z}_2\times\mathbb{Z}_4$ & 10 &
147.2.1.1.L,
148.2.1.1.L,
162.1.2.3.L,
163.1.2.3.L,
164.1.2.3.L,
165.1.2.3.L,
166.1.2.3.L,
167.1.2.3.L,
175.1.2.3.L,
176.1.2.3.L \\
$(\mathbb{Z}_2)^{3}$ & 23 &
10.2.1.1.L,
10.2.1.3.L,
12.2.1.3.L,
47.1.2.3.L,
49.1.2.5.L,
51.1.2.7.L,
53.1.2.7.L,
55.1.2.5.L,
58.1.2.5.L,
65.1.2.5.L,
66.1.2.5.L,
83.1.2.3.L,
83.2.1.1.L,
83.2.1.4.L,
84.1.2.3.L,
87.2.1.1.L,
123.1.2.5.L,
124.1.2.5.L,
127.1.2.5.L,
128.1.2.5.L,
175.2.1.1.L,
191.1.2.5.L,
192.1.2.5.L \\
$(\mathbb{Z}_2)^{4}$ & 6 &
12.1.1.1.L,
13.1.1.1.L,
15.1.1.1.L,
81.1.1.1.L,
84.1.1.1.L,
87.1.1.1.L \\
$(\mathbb{Z}_2)^{3}\times\mathbb{Z}_4$ & 7 &
2.2.1.1.L,
10.1.2.3.L,
11.1.2.3.L,
12.1.2.3.L,
13.1.2.3.L,
14.1.2.3.L,
15.1.2.3.L \\
$(\mathbb{Z}_2)^{2}\times(\mathbb{Z}_4)^{2}$ & 2 &
147.1.1.1.L,
148.1.1.1.L \\
$(\mathbb{Z}_2)^{6}$ & 3 &
10.1.1.1.L,
83.1.1.1.L,
175.1.1.1.L \\
$(\mathbb{Z}_2)^{6}\times(\mathbb{Z}_4)^{2}$ & 1 &
2.1.1.1.L \\
\hline
9& 404 & \\
\end{tabular}
\label{tab:collinear-double-indicators}
\end{ruledtabular}
\end{table*}

\clearpage
\SSGPreviewTable{table-double-coplanar-si}{38}
\clearpage
\SSGPreviewTable{table-double-noncoplanar-si}{38}
\clearpage
\begin{table*}[!t]
\begin{ruledtabular}
	\caption{Symmetry-based indicators of magnon band topology for the 1,421 collinear SSGs (single-valued). Only the 404 SSGs with nontrivial SI groups are listed, grouped by SI group. The columns give the SI group, the number of SSGs with that SI group, and the corresponding SSG serial numbers. The corresponding double-valued results are tabulated in Supplementary Table~\ref{tab:collinear-double-indicators}.}
\begin{tabular}{ccp{0.78\textwidth}}%\hline\hline
 SI & Number & \shortstack{SSG\\serial number} \\ 
%\cline{3-4}
\hline
$\mathbb{Z}_{2}$ & 241 &
3.2.1.1.L,
3.2.1.2.L,
5.2.1.2.L,
10.1.2.2.L,
10.2.1.4.L,
11.2.1.1.L,
11.2.1.2.L,
12.2.1.5.L,
12.2.1.6.L,
13.1.2.2.L,
13.2.1.2.L,
14.2.1.1.L,
15.2.1.2.L,
16.1.2.1.L,
17.1.2.2.L,
18.1.2.2.L,
21.1.2.2.L,
25.1.2.2.L,
25.2.1.3.L,
27.1.2.2.L,
27.2.1.1.L,
27.2.1.3.L,
28.1.2.3.L,
30.1.2.3.L,
32.1.2.2.L,
34.1.2.2.L,
35.1.2.2.L,
35.2.1.3.L,
37.1.2.2.L,
37.2.1.1.L,
39.2.1.3.L,
42.2.1.7.L,
45.2.1.1.L,
47.2.1.3.L,
48.2.1.1.L,
49.1.2.2.L,
49.2.1.1.L,
49.2.1.2.L,
49.2.1.3.L,
49.2.1.4.L,
49.2.1.5.L,
49.2.1.6.L,
50.2.1.1.L,
50.2.1.2.L,
50.2.1.3.L,
51.1.2.6.L,
51.2.1.3.L,
51.2.1.7.L,
52.1.2.5.L,
53.1.2.5.L,
53.2.1.1.L,
53.2.1.2.L,
53.2.1.3.L,
53.2.1.4.L,
54.1.2.3.L,
54.1.2.5.L,
54.2.1.1.L,
54.2.1.2.L,
54.2.1.3.L,
54.2.1.4.L,
55.1.2.4.L,
55.2.1.3.L,
56.1.2.2.L,
56.1.2.4.L,
57.1.2.5.L,
57.1.2.7.L,
57.2.1.3.L,
58.1.2.4.L,
59.1.2.5.L,
59.2.1.3.L,
60.1.2.5.L,
60.1.2.6.L,
61.1.2.3.L,
62.1.2.5.L,
62.1.2.6.L,
62.1.2.7.L,
63.1.2.7.L,
63.2.1.5.L,
63.2.1.6.L,
63.2.1.7.L,
64.1.2.6.L,
64.2.1.1.L,
64.2.1.2.L,
64.2.1.5.L,
64.2.1.7.L,
65.2.1.3.L,
65.2.1.10.L,
65.2.1.11.L,
66.1.2.2.L,
66.2.1.1.L,
66.2.1.2.L,
66.2.1.3.L,
66.2.1.4.L,
66.2.1.5.L,
66.2.1.6.L,
67.2.1.3.L,
67.2.1.7.L,
67.2.1.8.L,
68.1.2.2.L,
68.2.1.1.L,
68.2.1.2.L,
68.2.1.3.L,
68.2.1.4.L,
69.2.1.3.L,
69.2.1.6.L,
71.2.1.2.L,
71.2.1.4.L,
72.2.1.1.L,
72.2.1.4.L,
72.2.1.5.L,
72.2.1.6.L,
73.2.1.1.L,
74.2.1.2.L,
74.2.1.3.L,
75.1.2.1.L,
75.2.1.1.L,
75.2.1.2.L,
75.2.1.4.L,
77.1.2.1.L,
77.2.1.4.L,
79.2.1.1.L,
79.2.1.2.L,
81.1.2.1.L,
81.2.1.2.L,
83.1.2.2.L,
83.2.1.5.L,
84.1.2.2.L,
84.2.1.2.L,
85.1.2.2.L,
85.2.1.1.L,
85.2.1.2.L,
86.1.2.2.L,
86.2.1.1.L,
87.1.2.1.L,
87.2.1.3.L,
87.2.1.4.L,
88.1.2.1.L,
89.1.2.1.L,
90.1.2.1.L,
93.1.2.1.L,
94.1.2.1.L,
99.1.2.1.L,
99.2.1.3.L,
100.1.2.1.L,
101.1.2.1.L,
101.1.2.3.L,
102.1.2.1.L,
103.1.2.1.L,
103.1.2.2.L,
103.1.2.3.L,
103.2.1.1.L,
104.1.2.1.L,
104.1.2.2.L,
105.1.2.1.L,
105.1.2.2.L,
106.1.2.1.L,
106.1.2.2.L,
108.2.1.1.L,
112.1.2.2.L,
114.1.2.2.L,
116.1.2.2.L,
119.1.2.1.L,
120.1.2.1.L,
121.1.2.1.L,
122.1.2.1.L,
123.2.1.3.L,
124.1.2.3.L,
124.1.2.6.L,
124.1.2.7.L,
124.2.1.1.L,
124.2.1.2.L,
124.2.1.4.L,
125.1.2.5.L,
125.1.2.7.L,
126.1.2.5.L,
126.1.2.6.L,
126.1.2.7.L,
127.2.1.3.L,
128.1.2.6.L,
128.1.2.7.L,
129.1.2.5.L,
129.2.1.3.L,
130.1.2.3.L,
130.1.2.5.L,
130.1.2.6.L,
130.1.2.7.L,
131.1.2.6.L,
132.1.2.7.L,
133.1.2.5.L,
133.1.2.6.L,
133.1.2.7.L,
134.1.2.5.L,
134.1.2.7.L,
135.1.2.6.L,
136.1.2.7.L,
137.1.2.5.L,
137.1.2.6.L,
138.1.2.5.L,
138.1.2.7.L,
139.2.1.3.L,
140.2.1.1.L,
140.2.1.7.L,
141.1.2.5.L,
141.1.2.7.L,
142.1.2.5.L,
142.1.2.7.L,
162.2.1.1.L,
162.2.1.2.L,
164.2.1.1.L,
164.2.1.2.L,
166.2.1.1.L,
166.2.1.2.L,
168.2.1.1.L,
171.2.1.1.L,
172.2.1.1.L,
175.1.2.2.L,
175.2.1.2.L,
177.1.2.1.L,
180.1.2.1.L,
181.1.2.1.L,
183.1.2.1.L,
183.2.1.4.L,
184.1.2.1.L,
191.1.2.6.L,
191.1.2.7.L,
191.2.1.3.L,
192.1.2.3.L,
192.1.2.6.L,
192.1.2.7.L,
193.1.2.5.L,
193.1.2.6.L,
193.1.2.7.L,
194.1.2.5.L,
194.1.2.6.L,
194.1.2.7.L,
201.2.1.1.L,
204.2.1.2.L,
222.1.2.3.L,
224.1.2.3.L,
227.1.2.3.L,
228.1.2.3.L \\
$(\mathbb{Z}_{2})^{2}$ & 111 &
3.1.1.1.L,
10.2.1.2.L,
10.2.1.5.L,
11.1.1.1.L,
12.2.1.1.L,
12.2.1.2.L,
12.2.1.4.L,
13.2.1.1.L,
13.2.1.3.L,
13.2.1.4.L,
14.1.1.1.L,
15.2.1.1.L,
27.1.1.1.L,
37.1.1.1.L,
48.1.1.1.L,
48.1.2.3.L,
49.1.1.1.L,
49.1.2.4.L,
50.1.1.1.L,
50.1.2.4.L,
50.1.2.5.L,
51.1.2.5.L,
52.1.1.1.L,
52.1.2.6.L,
52.1.2.7.L,
53.1.1.1.L,
53.1.2.6.L,
54.1.1.1.L,
54.1.2.6.L,
54.1.2.7.L,
56.1.1.1.L,
56.1.2.5.L,
57.1.2.6.L,
58.1.1.1.L,
59.1.2.4.L,
60.1.1.1.L,
60.1.2.7.L,
63.1.2.5.L,
63.1.2.6.L,
64.1.2.5.L,
64.1.2.7.L,
65.1.2.4.L,
66.1.1.1.L,
66.1.2.4.L,
67.1.2.4.L,
67.1.2.5.L,
68.1.1.1.L,
68.1.2.4.L,
68.1.2.5.L,
69.1.2.3.L,
70.1.1.1.L,
70.1.2.3.L,
71.1.2.3.L,
72.1.2.4.L,
72.1.2.5.L,
73.1.2.3.L,
74.1.2.4.L,
74.1.2.5.L,
75.1.1.1.L,
77.1.1.1.L,
81.2.1.1.L,
81.2.1.3.L,
82.1.1.1.L,
82.2.1.1.L,
83.1.2.1.L,
83.2.1.2.L,
83.2.1.3.L,
84.1.2.1.L,
84.2.1.1.L,
85.1.1.1.L,
85.1.2.1.L,
85.1.2.3.L,
86.1.1.1.L,
86.1.2.1.L,
86.1.2.3.L,
87.1.2.3.L,
87.2.1.2.L,
88.1.1.1.L,
88.1.2.3.L,
103.1.1.1.L,
111.1.2.1.L,
112.1.2.1.L,
113.1.2.1.L,
114.1.2.1.L,
115.1.2.1.L,
116.1.2.1.L,
117.1.2.1.L,
118.1.2.1.L,
124.1.1.1.L,
128.1.1.1.L,
130.1.1.1.L,
131.1.2.5.L,
132.1.2.5.L,
135.1.2.5.L,
136.1.2.5.L,
139.1.2.5.L,
140.1.2.5.L,
162.1.1.1.L,
163.1.1.1.L,
164.1.1.1.L,
165.1.1.1.L,
166.1.1.1.L,
167.1.1.1.L,
168.1.1.1.L,
171.1.1.1.L,
172.1.1.1.L,
176.1.1.1.L,
184.1.1.1.L,
192.1.1.1.L,
201.1.1.1.L,
203.1.1.1.L \\
$\mathbb{Z}_{2}\times\mathbb{Z}_{4}$ & 10 &
147.2.1.1.L,
148.2.1.1.L,
162.1.2.3.L,
163.1.2.3.L,
164.1.2.3.L,
165.1.2.3.L,
166.1.2.3.L,
167.1.2.3.L,
175.1.2.3.L,
176.1.2.3.L \\
$(\mathbb{Z}_{2})^{3}$ & 23 &
10.2.1.1.L,
10.2.1.3.L,
12.2.1.3.L,
47.1.2.3.L,
49.1.2.5.L,
51.1.2.7.L,
53.1.2.7.L,
55.1.2.5.L,
58.1.2.5.L,
65.1.2.5.L,
66.1.2.5.L,
83.1.2.3.L,
83.2.1.1.L,
83.2.1.4.L,
84.1.2.3.L,
87.2.1.1.L,
123.1.2.5.L,
124.1.2.5.L,
127.1.2.5.L,
128.1.2.5.L,
175.2.1.1.L,
191.1.2.5.L,
192.1.2.5.L \\
$(\mathbb{Z}_{2})^{4}$ & 6 &
12.1.1.1.L,
13.1.1.1.L,
15.1.1.1.L,
81.1.1.1.L,
84.1.1.1.L,
87.1.1.1.L \\
$(\mathbb{Z}_{2})^{3}\times\mathbb{Z}_{4}$ & 7 &
2.2.1.1.L,
10.1.2.3.L,
11.1.2.3.L,
12.1.2.3.L,
13.1.2.3.L,
14.1.2.3.L,
15.1.2.3.L \\
$(\mathbb{Z}_{2})^{2}\times(\mathbb{Z}_{4})^{2}$ & 2 &
147.1.1.1.L,
148.1.1.1.L \\
$(\mathbb{Z}_{2})^{6}$ & 3 &
10.1.1.1.L,
83.1.1.1.L,
175.1.1.1.L \\
$(\mathbb{Z}_{2})^{6}\times(\mathbb{Z}_{4})^{2}$ & 1 &
2.1.1.1.L \\
\hline
9& 404 & \\
\end{tabular}
\label{tab:collinear-single-indicators}
\end{ruledtabular}
\end{table*}

\clearpage
\SSGPreviewTable{table-single-coplanar-si}{36}
\clearpage
\SSGPreviewTable{table-single-noncoplanar-si}{38}
\clearpage
\endgroup

\SSGPreviewTable{table-disconnected-ebr-double}{0}
\SSGPreviewTable{table-disconnected-ebr-single}{0}
\clearpage

\begin{table}[!t]
\begin{ruledtabular}
	\caption{All kinds of symmetry-based indicators of magnon band structures in the single-valued SSGs.}
\begin{tabular}{crrr}%\hline\hline
 SI  & \multicolumn{3}{c}{Number of spin space groups} \\ 
 \cline{2-4}
($\ZSSG$) & Collinear& Coplanar & Noncoplanar \\ \hline
$\mathbb{Z}_{2}$ & 241 & 5\,330 & 41\,479 \\
$\mathbb{Z}_{3}$ & 0 & 0 & 1\,091 \\
$\mathbb{Z}_{4}$ & 0 & 0 & 1\,479 \\
$\mathbb{Z}_{6}$ & 0 & 0 & 527 \\
$\mathbb{Z}_{12}$ & 0 & 0 & 116 \\
$(\mathbb{Z}_{2})^{2}$ & 111 & 516 & 13\,347 \\
$\mathbb{Z}_{2}\times\mathbb{Z}_{4}$ & 10 & 68 & 1\,281 \\
$\mathbb{Z}_{2}\times\mathbb{Z}_{6}$ & 0 & 0 & 46 \\
$\mathbb{Z}_{2}\times\mathbb{Z}_{12}$ & 0 & 0 & 170 \\
$(\mathbb{Z}_{3})^{2}$ & 0 & 0 & 84 \\
$\mathbb{Z}_{3}\times\mathbb{Z}_{6}$ & 0 & 0 & 215 \\
$(\mathbb{Z}_{4})^{2}$ & 0 & 0 & 546 \\
$(\mathbb{Z}_{6})^{2}$ & 0 & 0 & 86 \\
$(\mathbb{Z}_{2})^{3}$ & 23 & 300 & 2\,107 \\
$(\mathbb{Z}_{2})^{2}\times\mathbb{Z}_{4}$ & 0 & 0 & 585 \\
$(\mathbb{Z}_{3})^{3}$ & 0 & 0 & 125 \\
$(\mathbb{Z}_{4})^{3}$ & 0 & 0 & 369 \\
$(\mathbb{Z}_{6})^{3}$ & 0 & 0 & 159 \\
$(\mathbb{Z}_{2})^{4}$ & 6 & 0 & 57 \\
$(\mathbb{Z}_{2})^{3}\times\mathbb{Z}_{4}$ & 7 & 16 & 103 \\
$(\mathbb{Z}_{2})^{2}\times(\mathbb{Z}_{4})^{2}$ & 2 & 0 & 0 \\
$(\mathbb{Z}_{2})^{6}$ & 3 & 0 & 0 \\
$(\mathbb{Z}_{2})^{6}\times(\mathbb{Z}_{4})^{2}$ & 1 & 0 & 0 \\
\hline
Total: 23& 404 & 6\,230 & 63\,972 \\
\end{tabular}
\label{tab:results-single-indicator-distribution}
\end{ruledtabular}
\end{table}

\clearpage

% Six table previews: all SSGs, one SSG per row with ten columns.
% Required packages in the preamble: amsmath, amssymb, array, longtable.
\clearpage
\onecolumngrid
\SSGPreviewTable{table-characterization-collinear-double}{103}
\clearpage
\SSGPreviewTable{table-characterization-collinear-single}{103}
\clearpage
\SSGPreviewTable{table-characterization-coplanar-double}{99}
\clearpage
\SSGPreviewTable{table-characterization-coplanar-single}{99}
\clearpage
\SSGPreviewTable{table-characterization-noncoplanar-double}{97}
\clearpage
\SSGPreviewTable{table-characterization-noncoplanar-single}{97}
\clearpage
\par\noindent\begin{minipage}{\linewidth}
\captionof{table}{The $k\cdot p$ models for MnGeO$_3$ and YMn$_2$ without SOC. The table lists the parameters of the Hamiltonian in Eq.~\eqref{eq:mngeo-kp-functions} for MnGeO$_3$ and of $H_M(\mathbf{k})$ for YMn$_2$.
The Cartesian wave vector $\mathbf k$ (in $\text{\AA}^{-1}$) is measured from $\Gamma$ in MnGeO$_3$ and from $M$ in YMn$_2$.
In MnGeO$_3$, the $k_z$ axis is parallel to the threefold axis.}
\label{tab:material-kp-parameters}
\begingroup
\footnotesize
\renewcommand{\arraystretch}{1.18}
\begin{ruledtabular}
\begin{tabular}{ccccc}
\multicolumn{2}{c}{MnGeO$_3$ at $\Gamma$} &
\multicolumn{2}{c}{YMn$_2$ at $M$} & \\
\cline{1-2}\cline{3-4}
Parameter & Value & Parameter & Value & Unit \\
\hline
$E_\Gamma-E_F$ & $15.34$ & $E_M-E_F$ & $255.04$ & meV \\
$v_z$ & $-0.524$ & $v_z$ & $0.0364$ & $\mathrm{eV}\,\text{\AA}$ \\
$c_\perp$ & $-3.636$ & $c_\perp$ & $-20.942$ & $\mathrm{eV}\,\text{\AA}^2$ \\
$c_z$ & $1.283$ & $c_z$ & $0.197$ & $\mathrm{eV}\,\text{\AA}^2$ \\
$\lambda$ & $5.181$ & $\lambda_1$ & $10.704$ & $\mathrm{eV}\,\text{\AA}^2$ \\
$\mu$ & $0.317-0.623i$ & $\lambda_2$ & $17.552$ & $\mathrm{eV}\,\text{\AA}^2$ \\
\end{tabular}
\end{ruledtabular}
\endgroup
\end{minipage}\par\medskip

\par\noindent\begin{minipage}{\linewidth}
\captionof{table}{Dirac nodes in MnGeO$_3$ without and with SOC.
$(k_x,k_y,k_z)$ are fractional coordinates in the magnetic primitive reciprocal basis.
Without SOC, $C=(C_\uparrow,C_\downarrow)$ gives the Chern numbers of the lower branch in the two spin sectors.
With SOC, these spin-resolved charges are undefined. The node at $\Gamma$ without SOC is quadratic; all other nodes are linear.}
\label{tab:mngeo-dirac-nodes}
\begingroup
\footnotesize
\renewcommand{\arraystretch}{1.06}
\centering
\setlength{\tabcolsep}{0pt}
\begin{tabular}{wc{.31\linewidth}wc{.19\linewidth}|wc{.31\linewidth}wc{.19\linewidth}}
\hline\hline
$(k_x,k_y,k_z)$ & $C$ & $(k_x,k_y,k_z)$ & $C$ \\
\hline
\multicolumn{4}{c}{Without SOC} \\
$(0.000,0.000,0.000)$ & $(+2,-2)$ & $(-0.039,0.007,0.139)$ & $(+1,-1)$ \\
$(-0.225,-0.225,-0.225)$ & $(-1,+1)$ & $(-0.117,0.058,0.017)$ & $(-1,+1)$ \\
$(0.225,0.225,0.225)$ & $(-1,+1)$ & $(0.117,-0.058,-0.017)$ & $(-1,+1)$ \\
$(0.139,-0.039,0.007)$ & $(+1,-1)$ & $(0.058,0.017,-0.117)$ & $(-1,+1)$ \\
$(0.007,0.138,-0.039)$ & $(+1,-1)$ & $(-0.058,-0.017,0.117)$ & $(-1,+1)$ \\
$(-0.139,0.039,-0.007)$ & $(+1,-1)$ & $(0.017,-0.117,0.058)$ & $(-1,+1)$ \\
$(0.039,-0.007,-0.139)$ & $(+1,-1)$ & $(-0.017,0.117,-0.058)$ & $(-1,+1)$ \\
$(-0.007,-0.138,0.039)$ & $(+1,-1)$ &  &  \\
\hline
\multicolumn{4}{c}{With SOC} \\
$(-0.006,-0.006,-0.006)$ & --- & $(0.225,0.225,0.225)$ & --- \\
\hline\hline
\end{tabular}
\endgroup
\end{minipage}\par\medskip

\clearpage
\SSGPreviewTable{material_classification_table}{108}
\clearpage

\end{document}